\documentclass[aps,prx,twocolumn,reprint,floatfix, superscriptaddress]{revtex4-2}
\usepackage{graphicx,amsmath,physics,amssymb}
\usepackage{color}
\usepackage{cancel}
\usepackage[colorlinks=true]{hyperref}

\begin{document}

\title{Non-Markovian two-photon emission and bound-states in structured baths}
\author{Tom\'as Levy-Yeyati}
\email{tomas.levy@iff.csic.es}
\affiliation{Quantum Advanced Research Center (QuARC), CSIC, Calle Serrano 113b, 28006 Madrid, Spain}
\affiliation{Institute of Fundamental Physics IFF-CSIC, Calle Serrano 113b, 28006 Madrid, Spain.}

\author{Alfonso Lanuza}
\affiliation{Centro Universitario de la Defensa de Zaragoza, Ctra. de Huesca s/n, E-50090 Zaragoza, Spain}
\author{Tom\'as Ramos}
\affiliation{Quantum Advanced Research Center (QuARC), CSIC, Calle Serrano 113b, 28006 Madrid, Spain}
\affiliation{Institute of Fundamental Physics IFF-CSIC, Calle Serrano 113b, 28006 Madrid, Spain.}
\author{Alejandro Gonz\'alez-Tudela}
\email{a.gonzalez-tudela@csic.es}
\affiliation{Quantum Advanced Research Center (QuARC), CSIC, Calle Serrano 113b, 28006 Madrid, Spain}
\affiliation{Institute of Fundamental Physics IFF-CSIC, Calle Serrano 113b, 28006 Madrid, Spain.}

\begin{abstract}
Two-photon spontaneous emission, in which an excited emitter decays by emitting a photon pair through intermediate virtual states, is a nonlinear process of fundamental and technological interest. However, its higher-order nature makes it hard to observe unless it is enhanced. Structured photonic environments provide a natural way of doing so through their density-of-states divergences and band gaps, yet the interplay between such non-analytic spectral densities and two-photon processes lies beyond standard Born-Markov treatments and remains largely unexplored. Here, we derive an exact description of the spontaneous decay of a doubly-excited ladder-type emitter in structured baths of different spectral densities and statistics. We apply this description to spectral densities featuring semi-infinite and finite band structures with band-edge singularities, as well as those arising from the non-local couplings of giant atoms, finding several phenomena emerging from the interplay between nonlinearities and structured spectral densities. In particular, we identify the formation of two-photon bound states in the associated band-gaps, whose nature and number depends on the bath statistics, as well as the appearance of what we label as half-bound states, in which one photon is emitted while the other remains bound. When the emitter is resonant with the band-modes, we identify regimes in which single-photon processes are suppressed but the emitter still decays by emitting frequency-anticorrelated photon pairs at a rate that depends on the statistics, as well as the appearance of two-photon bound-states in the continuum with no counterpart at the single-photon level. These results provide the starting point to understand and engineer novel multi-photon and multi-emitter processes in structured environments, with implications for many-body quantum optics and quantum simulation.
\end{abstract}

\maketitle
\section{Introduction}\label{sec:intro}
In 1931, G\"oppert-Mayer~\cite{GoeppertMayer1931} introduced a new quantum-mechanical process to explain the metastable decay of the hydrogen $2s$ level~\cite{BreitTeller1940} in which an excited emitter relaxes to its ground state by emitting a pair of photons through intermediate virtual states. Since then, the nonlinear nature of these two-photon spontaneous emission processes has attracted considerable interest~\cite{Hayat2011}, owing to their potential for generating non-classical states of light with temporal and frequency correlations~\cite{SanchezMunoz2014,Munoz2018a,Yang25}, enhancing entanglement-generation rates beyond parametric down-conversion~\cite{Hayat2007,Hayat2008,Ota2011,Wu2026}, enabling quantum-enhanced microscopy~\cite{Varnavski2020,Mukamel2020,Eshun2022,RaymerLandesMarcus2021}, and engineering attosecond-science sources~\cite{Wang2022}. Observing and harnessing these processes, however, remains an outstanding challenge, since two-photon matrix elements are generally much weaker than single-photon ones. Two approaches have therefore been pursued: either suppressing single-photon processes, e.g. through selection rules~\cite{Lipeles1965,Felicetti18}, or spectrally engineering the photonic environment to enhance the two-photon transitions, e.g., by judiciously coupling the emitters to single-mode
cavities~\cite{BruneTheory1987,Brune1987,Gauthier1992,Hayat2007,SanchezMunoz2015,delValle2013,Ota2011,Liu2025,Wu2026,Hazra2024,Muniz2019}, or to other nanophotonic
structures~\cite{Poddubny2012,Muniz2020,Nevet2010,Rivera2016,RiveraKaminer2020,smeets2023,DalNegro2021,Smeets2025,Chuikin2025}.

\begin{figure}[tb]
    \centering
    \includegraphics[width=0.99\linewidth]{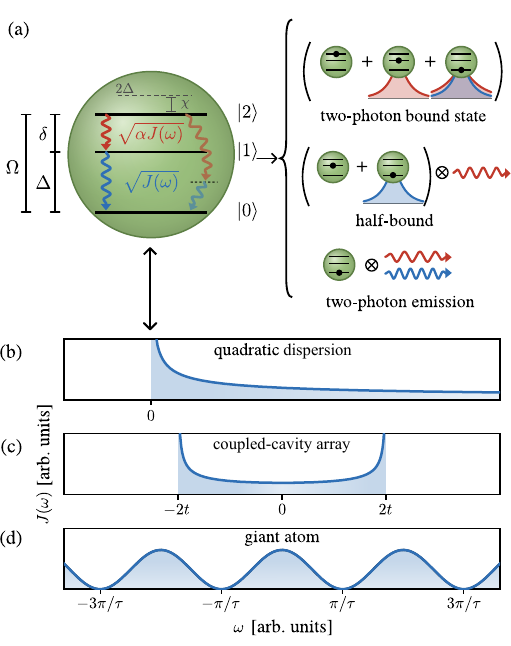}
    \caption{(a) Scheme of the three-level ladder-type emitter coupled to a structured bath with spectral density $J(\omega)$, and of the possible outcomes of its two-photon decay. The transitions $\ket{1}\leftrightarrow\ket{0}$ and $\ket{2}\leftrightarrow\ket{1}$ have energies $\Delta$ and $\delta=\Delta+\chi$, respectively, and couple to the bath with strengths $\sqrt{J(\omega)}$ and $\sqrt{\alpha J(\omega)}$, respectively. Besides the cascade process (solid arrows), where each photon is emitted sequentially with well-defined individual frequencies given by each transition $\Delta$ and $\delta$, the emitter can also decay through a virtual two-photon process (faded arrows) with well-defined total energy given by $\Omega=\Delta+\delta=2\Delta+\chi$. On the right, the three asymptotic outcomes: a two-body bound state, in which both photons remain localized around the emitter; a ``half-bound'' state, in which one photon escapes and the other remains bound; and two-photon emission, either cascaded or as a virtual two-photon process. (b-d) Spectral densities considered: (b) a semi-infinite band with a band-edge divergence, as for a quadratic dispersion; (c) a finite band with divergences at both edges, as for a nearest-neighbor coupled-cavity array with strength $t$; and (d) an oscillating spectral density with discrete zeros, as for a giant atom coupled at two points of a linear waveguide separated by a delay $\tau$.}
    \label{fig:1}
\end{figure}

Recent experimental advances integrating emitters with structured
baths in optical~\cite{goban13a,thompson13a,goban15a,hood16a,Beguin2020a,Zhou2023,Kim2019a,Samutpraphoot2020,Dordevic2021,Menon2024,Tiranov2023,evans18a,Lukin2022a,Rugar2020,Rugar2021,Hansen2025,Fayard2022a,Bouscal2024,Margalit2026,Lange2024,fournier2026lattice} and
microwave~\cite{liu17a,Sundaresan2019,Mirhosseini2019,Scigliuzzo2022,Kim2020b,Zhang2022,Owens2022,jouanny_superstrong_2025} regimes enable the
simultaneous combination of both approaches: suppressing single-photon processes while enhancing
two-photon ones. This is possible thanks to the ability to engineer spectral densities that feature,
at the same time, photonic band gaps and slow-light divergences. However, such structured spectral densities challenge the Markov approximations commonly used to describe two-photon spontaneous emission~\cite{BruneTheory1987,Brune1987,Gauthier1992,SanchezMunoz2015,delValle2013,Liu2025,Hazra2024,Muniz2019,Poddubny2012,Muniz2020,Nevet2010,Rivera2016,RiveraKaminer2020,smeets2023,DalNegro2021,Smeets2025,Chuikin2025}. While at the single-excitation level, the consequences of this Markov breakdown, such as non-exponential decays~\cite{bykov75a,john90a,kurizki90a,john94a,tanaka06a,garmon13a,Garmon2019,calajo16a,sanchezburillo17a,Gonzalez-Tudela2017b,Gonzalez-Tudela2017a,Lanuza2022,Vicenzio2025,DiBenedetto2025,Pinto2025, DiBenedetto2026} are well understood, for two-excitation dynamics, exact results exist only for particular spectral densities or emitter configurations~\cite{Dalton2003,Lanuza2024,Shi2016,Shi2018,Trivedi2021,LiWang2025,Gao2024,Chang2026,Rieck2026}.

In this work, we study the decay of a three-level ladder-type emitter coupled to a structured bath characterized by a general spectral density $J(\omega)$ [see Fig.~\ref{fig:1}(a)]. For the sake of generality, we consider a model that accounts for the two types of nonlinearities that such an emitter can display, namely, in the transition energies and in the light-matter couplings. Besides, we also study all the possible statistics of the emitted radiation which, in general, will consist either on distinguishable or identical bosons, but we also take the possibility of it consisting on identical fermions. For each case, we obtain the exact two-excitation self-energy, decay channels and long-time asymptotics, in close analogy with the single-excitation problem, and we apply these results to three illustrative spectral densities with different structure [Figs.~\ref{fig:1}(b-d)]. Like this, we identify the emergence of different classes of two-photon bound-states both in the continuum (BIC) and out-of-the-continuum, whose nature and number depend on the statistics of the bath, and which in some cases have no single-excitation counterpart. Beyond these bound states, we also characterize a virtual two-photon decay regime, in which the emission consists of two frequency-anticorrelated bath excitations at a statistics-dependent decay rate; as well as a different regime in which one excitation is radiated while the other remains bound to the emitter, which we call the half-bound regime. 

The manuscript is organized as follows: in Sec.~\ref{sec:model} we introduce the model and the spectral densities considered. In Sec.~\ref{sec:formalism} we present the exact framework for treating the one- and two-excitation problem and derive general results for arbitrary spectral densities. In Sec.~\ref{sec:Examples}, we consider specific spectral densities, exemplifying the general results and analyzing the different emerging phenomena. Finally, in Sec.~\ref{sec:conclusions}, we summarize our findings, mention potential implementations to observe these phenomena, and discuss the perspectives they open.

\section{Model}\label{sec:model}
We consider a three-level emitter, with ground state $\ket{0}$ and excited states $\ket{1}$ and $\ket{2}$, coupled to a structured photonic bath, as depicted in Fig.~\ref{fig:1}(a). Within the rotating-wave approximation, and setting $\hbar\equiv1$, the Hamiltonian $\hat H=\hat H_S+\hat H_B+\hat H_I$ reads:
\begin{align}\label{eq:H}
    \nonumber
    \hat H_S&=\Delta\ \hat\sigma_{11}+\Omega\ \hat\sigma_{22}\ ,\\
    \nonumber
    \hat H_B&=\int d\omega\ \omega\left(\hat u_\omega^\dagger\hat u_\omega+\hat l_\omega^\dagger\hat l_\omega\right)\ ,\\
    \hat H_I&=\int d\omega\ \sqrt{J(\omega)}\left(\hat l_\omega^\dagger\hat\sigma_{01}+\sqrt{\alpha}\ \hat u_\omega^\dagger\hat\sigma_{12}\right)+\text{h.c.}\ ,
\end{align}
where $\hat\sigma_{nm}=\ket{n}\bra{m}$ is an emitter transition operator, and $\hat l_\omega$ ($\hat u_\omega$) annihilates a photon of frequency $\omega$ absorbed by the lower $\ket{1}\leftrightarrow\ket{0}$ (upper, $\ket{2}\leftrightarrow\ket{1}$), transition. The lower transition couples to its bath through the spectral density, $J(\omega)=g(\omega)^2\rho(\omega)$, where $\rho(\omega)$, is the density of states and $g(\omega)$ a real coupling strength. We consider that the upper transition couples to its bath with the same spectral density profile, but rescaled by a factor $\alpha$. We express all frequencies in a frame rotating at a characteristic frequency of the bath, $\omega_c$, in which the lower and upper transitions have bare frequencies $\Delta$ and $\delta$, respectively, and the doubly-excited state has thus bare frequency
\begin{equation}\label{eq:Omega}
    \Omega\equiv\Delta+\delta\equiv2\Delta+\chi\ ,
\end{equation}
where $\chi=\delta-\Delta$ is the anharmonicity of the emitter's upper transition with respect to the lower one \footnote{Single-excitation energies, such as $\Delta$, $\delta$, are detunings from $\omega_c$, while two-excitation energies, such as $\Omega$, are detunings from $2\omega_c$.}. Since $\hat H$ conserves the number of excitations, $\hat N=\hat\sigma_{11}+2\hat\sigma_{22}+\int d\omega\,(\hat u_\omega^\dagger\hat u_\omega+\hat l_\omega^\dagger\hat l_\omega)$, the emitter needs to emit two photons to relax from $\ket{2}$ to $\ket{0}$. Our goal is to characterize this decay process, that is, the evolution of the initial state $\ket{2}\otimes\ket{\text{vac}}$.

\subsection{Bath statistics}
We consider that the photons emitted by each transition can be either distinguishable or identical~\cite{Dalton2003,Kolchin11,T.Y.Li2015}, and we label each situation with the parameter $\zeta$. To each bath statistics then corresponds different commutation relations of the bath operators:
\begin{align}\label{eq:stats}
    \nonumber
    &\zeta=0:\  [\hat u_\omega,\hat u_{\omega'}^\dagger]=[\hat l_\omega,\hat l_{\omega'}^\dagger]=\delta(\omega-\omega')\ ,\ \ [\hat u_\omega,\hat l_{\omega'}^\dagger]=0\ ,\\
    &\zeta=\pm1:\ \hat u_\omega=\hat l_\omega\equiv\hat a_\omega\ ,\ \ \hat a_\omega\hat a_{\omega'}^\dagger-\zeta\,\hat a_{\omega'}^\dagger\hat a_\omega=\delta(\omega-\omega')\ ,
\end{align}
with $\hat H_B=\int d\omega\ \omega\ \hat a_\omega^\dagger\hat a_\omega$ in the case of identical particles. For distinguishable baths ($\zeta=0$), e.g., when the two transitions couple to different polarizations~\cite{Benson2000,ostfeld2022} or to different species of matter wave emulations~\cite{krinner18a,Kwon2022FormationLattice,Kim2024a}, a photon emitted in the upper transition cannot be reabsorbed by the lower one. For identical bosons ($\zeta=+1$) it can, which opens exchange processes that are absent for $\zeta=0$. Although most implementations are bosonic, we extend, for completeness, our analysis to the case of a fermionic bath ($\zeta=-1$)~\cite{Windt2023,Neler_2020,sindel05a}, where the emitter operators $\hat \sigma_{nm}$ have to be fermionic themselves so that the Hamiltonian respects fermionic parity. In that case, the bath represents fermionic excitations above the Fermi sea level, modifying the sign of the exchange processes and resulting in qualitative and quantitative differences in the regime where virtual two-excitation bath processes dominate. In the outlook, we will point out to different platforms where such fermionic bath couplings could be realized.

Let us emphasize that, for a bath of identical bosons, the emitter can depart from a harmonic oscillator in two independent ways: through its energies, $\chi\neq0$, which is the nonlinearity typically considered in the literature, and through its couplings, $\alpha\neq2$, which sets the ratio between the decay rates of its two transitions. For $\alpha=2$, the operator coupling to the bath modes, $\hat \sigma_{01}+\sqrt{\alpha}\,\hat\sigma_{12}$, coincides with a bosonic operator, $\hat b\ket{n}=\sqrt{n}\ket{n-1}$, restricted to $n\leq2$, and the emitter becomes a Kerr resonator, as, e.g., a transmon in the rotating wave approximation~\cite{Koch2007}:
\begin{equation}\label{eq:Kerr}
    \hat H_S=\Delta\,\hat b^\dagger\hat b+\hat V\ ,\quad \hat V=\frac{\chi}{2}\,\hat b^\dagger\hat b^\dagger\hat b\,\hat b\ .
\end{equation}
Setting $\chi=0$ then defines the linear Hamiltonian,
\begin{equation}\label{eq:Hell}
    \hat H_\ell=\Delta\,\hat b^\dagger\hat b+\int d\omega\ \omega\ \hat a_\omega^\dagger\hat a_\omega+\int d\omega\sqrt{J(\omega)}\left(\hat a_\omega^\dagger\hat b+\text{h.c.}\right)\ ,
\end{equation}
whose dynamics is fully determined by that of a single excitation. As we show in Sec.~\ref{sec:formalism}, the solution of $\hat H_\ell$ can be used to solve the non-linear two-excitation problem for identical bosons for any $\chi$ and $\alpha$.

\subsection{Spectral densities}
To understand the different two-photon decay regimes that can appear, we consider three spectral densities, shown in Fig.~\ref{fig:1}(b-d), and denote by $B$ their frequency support, i.e., the single-photon band. The first one discussed in Sec.~\ref{subsec:quadratic} is that of a semi-infinite band with a quadratic dispersion of effective mass $m$. Choosing the reference frequency $\omega_c$ to be the band edge, the spectral density reads:
\begin{equation}\label{eq:sqrtDOS}
    J(\omega)=\frac{g^2}{\pi}\sqrt{\frac{m}{2\omega}}\ \theta(\omega)\ ,
\end{equation}
where $\theta(\omega)$ is the Heaviside step function, such that $B=(0,\infty)$ [Fig.~\ref{fig:1}(b)]. This spectral density defines a single energy scale, $\sqrt[3]{g^4m}$. Its band-edge divergence is already known to result in emitter-photon bound states and fractional decay for a single excitation~\cite{bykov75a,john90a,kurizki90a,john94a}, and will allow us to place one of the two single-photon transitions selectively in the bandgap enhancing the two-photon processes through its Van Hove divergence \cite{VanHove1953}.

The second spectral density we consider, in Sec.~\ref{subsec:TB}, is that of a coupled-cavity array with nearest-neighbor hopping $t$. Choosing $\omega_c$ at the center of the band, we have:
\begin{equation}\label{eq:CCA}
    J(\omega)=\frac{g^2}{\pi}\frac{\theta(2t-|\omega|)}{\sqrt{4t^2-\omega^2}}\ ,
\end{equation}
such that $B=(-2t,2t)$ and where $g$ is the coupling strength of the emitter to the bath, defining an independent energy scale competing with $t$ [Fig.~\ref{fig:1}(c)]. Its finite bandwidth yields two band edges, with two relevant differences from the previous case. First, the two single-photon transitions can be placed in opposite gaps, isolating the virtual two-photon decay channel. Second, it supports two single-photon bound states, one in each band gap which, in the two-photon regime, for identical bosons, can combine into a bound state in the continuum (BIC) with no single-photon counterpart.

The third spectral density we will consider in Sec.~\ref{subsec:giant} is that of a giant atom~\cite{FriskKockum2021,Leonforte2024,Joshi2023,Kannan_2020,Almanakly2026,Yang2026}, coupled locally with strength $g/2$ at two points separated by a distance $d$ along a waveguide with linear dispersion and group velocity $c$. It then reads,
\begin{equation}\label{eq:GA}
    J(\omega)=\frac{g^2}{2\pi c}\left[1+\cos(\omega\tau)\right]\ ,
\end{equation}
where $\tau=d/c$ is the associated delay between the coupling points and we choose $\omega_c\tau$ to be a multiple of $2\pi$ [Fig.~\ref{fig:1}(d)]. Then, $\gamma=g^2/c$ will set an energy scale of the problem, independent of the other scale given by the inverse delay $1/\tau$. Here there are no gaps, but $J(\omega)$ vanishes at the isolated frequencies $\omega\tau=(2j+1)\pi$, with $j\in\mathbb{Z}$, where a single-photon BIC can appear, such that $B=\mathbb{R}\setminus\{(2j+1)\pi/\tau\}$ \footnote{Throughout the text, we do not consider any 0D ``holes'' of the band as gaps, as the bare waveguide supports excitations for those energies.}. We take it as representative of other spectral densities featuring single-photon BICs, such as Dirac ones~\cite{Tudela2018,Garcia-Elcano2020}, and use it to study the fate of such states in the two-photon regime, showing that, for identical bosons, they survive the coupling nonlinearity, $\alpha\neq2$, but not the energy one, $\chi\neq0$, in agreement with the no-go theorem of Ref.~\cite{Chang2026} which considers $\alpha=2$. 

\section{General results}\label{sec:formalism}

The decay of the emitter from the state $\ket{n}\equiv\ket{n}\otimes\ket{\text{vac}}$, with $n=\{1,2\}$, is fully characterized by its propagator (or resolvent), $G_n(E)=\bra{n}(E-\hat H+i0^+)^{-1}\ket{n}$ \cite{CohenTannoudji1992}. Integrating out the states that contain bath excitations using a Feshbach projection method \cite{Feshbach64} that separates the state $\ket{n}$ of the excited emitter from the rest of the Hilbert space, see Appendix~\ref{app:projection}, the propagator takes the form
\begin{equation}\label{eq:Gn}
    G_n(E)=\frac{1}{E-E_n-\Sigma_n(E)}\ ,\ \Sigma_n(E)=\lambda_n(E)-\frac{i}{2}\Gamma_n(E)\ ,
\end{equation}
where we use the shorthand notation $G_n(E)\equiv  G_n(E+i0^+)$ and $\Sigma_n(E)\equiv\Sigma_n(E+i0^+)$, and where the bare energies are $E_1=\Delta$ and $E_2=\Omega$. The self-energy $\Sigma_n(E)$ contains all the effects of the bath: its real part $\lambda_n(E)$ is the Lamb shift of $\ket{n}$ and its imaginary part $\Gamma_n(E)$ its decay rate, given by Fermi's golden rule into all the final states of energy $E$. In a structured bath both depend strongly on $E$, and this dependence is the origin of all the non-trivial phenomena discussed in this work.

The outcome of the decay can be read from the spectral function, $ A_n(E)=-\frac{1}{\pi}\,\text{Im}\,G_n(E)$, which can be decomposed as:
\begin{equation}\label{eq:An}
    A_n(E)=\sum_j\mathcal R_{n,j}\,\delta(E-\mathcal E_{n,j})+\frac{1}{2\pi}\Gamma_n(E)\,|G_n(E)|^2\ ,
\end{equation}
which is the probability distribution of the energy of the final state \footnote{The energy variable $E$ and bound state energies $\mathcal E_{n,j}$ are single-particle energies for $n=1$ thus expressed as detunings from $\omega_c$; and two-particle energies for $n=2$ and thus rotating with $2\omega_c$.}. As such, it is normalized, $\int dE\,A_n(E)=1$, and its Fourier transform gives the survival amplitude, $\bra{n}\hat U(t)\ket{n}=\int dE\,A_n(E)\,e^{-iEt}$. Its continuum part describes the emission of photons, whose norm is the probability that the emitter decays. Its discrete part describes bound states, which appear as real poles of $G_n(E)$ at energies $\mathcal{E}_{n,j}$ where the decay rate vanishes,
\begin{equation}\label{eq:Poles}
    \mathcal E_{n,j}-E_n-\lambda_n(\mathcal E_{n,j})=0\ ,\quad \Gamma_n(\mathcal E_{n,j})=0\,.
\end{equation}
Their corresponding residue reads:
\begin{equation}\label{eq:residues}
     \mathcal R_{n,j}=\frac{1}{1-\partial_E\lambda_n(E)}\bigg|_{E=\mathcal E_{n,j}}\ ,
\end{equation}
which corresponds to the overlap squared of the bound state with $\ket{n}$. The residue is also equivalent to the long-time probability that the system remains in the corresponding bound sate. Let us emphasize that the condition $\Gamma_n(\mathcal E_{n,j})=0$ can be fulfilled in two ways: outside the support of $\Gamma_n(E)$, that is, in a band gap, or at an isolated zero inside it, in which case the bound state is a BIC. 

The problem of calculating the single and two-photon spontaneous  decay dynamics thus reduces to obtaining $\Sigma_n(E)$, which we do first for one excitation in Sec.~\ref{subsec:single}, where the results are known but serve as building blocks, and then for two excitations in Sec.~\ref{subsec:two}. From now on, we relabel $\epsilon_\mu\equiv\mathcal{E}_{1,\mu}$ and $R_\mu\equiv\mathcal{R}_{1,\mu}$ the single-excitation bound state energies and residues, and  $\mathcal{E}_j\equiv\mathcal{E}_{2,j}$ and $\mathcal{R}_j\equiv\mathcal{R}_{2,j}$ for the two excitation problem.

\subsection{Single excitation~\label{subsec:single}}

For a single excitation, the projected bath excitations are simply the bare photons emitted in the lower transition, $\ket{\omega}\equiv\ket{0}\otimes\hat l_\omega^\dagger\ket{\text{vac}}$, irrespective of the statistics $\zeta$. Thus, the self-energy can be shown to be [Appendix \ref{app:projection}]:
\begin{equation}\label{eq:SingleExcSelf}
    \Sigma_1(E)=\int d\omega\ \frac{J(\omega)}{E-\omega+i0^+}\, ,
\end{equation}
such that the single-photon decay rate is proportional to the spectral density as by the standard Fermi golden rule, $\Gamma_1(E)=2\pi J(E)$, being non-zero only within the single-photon band $B$. 

The real poles of $G_1(E)$, labeled by $\mu$, correspond to the well-known emitter-photon bound states~\cite{bykov75a,john90a,kurizki90a,john94a},
\begin{equation}\label{eq:SingleBound}
    \ket{\epsilon_\mu}=\sqrt{R_\mu}\left[\ket{1}+\int d\omega\ \frac{\sqrt{J(\omega)}}{\epsilon_\mu-\omega}\ket{\omega}\right]\ ,
\end{equation}
in which the excitation is shared between the emitter, with weight $R_\mu$, and a photonic cloud localized around it. They appear in the band gaps of the spectral densities of Eqs.~\eqref{eq:sqrtDOS} and~\eqref{eq:CCA}, and as a BIC at a zero of the spectral density of the giant atom [Eq.~\eqref{eq:GA}]. Starting from $\ket{1}$, the state at long times is
\begin{align}\label{eq:longtimesingle}
    \hat U(t)\ket{1}&\underset{t\to\infty}{\longrightarrow}\sum_\mu\sqrt{R_\mu}\ e^{-i\epsilon_\mu t}\ket{\epsilon_\mu}+\nonumber\\
    &\int d\omega\ \sqrt{J(\omega)}\ G_1(\omega)\ e^{-i\omega t}\ket{\omega}\ ,
\end{align}
that is, the excitation remains bound with probability $R_\mu$, giving rise to a fractional decay, or is emitted as a photon of frequency $\omega$ with probability density $A_{1\rightarrow0}(\omega)\equiv J(\omega)|G_1(\omega)|^2$, which is the continuum part of $A_1(E)=\sum_{\mu}R_\mu\delta (E-\epsilon_\mu)+A_{1\rightarrow0}(E)$ from Eq.~\eqref{eq:An}.

Let us finally emphasize that since $\Sigma_1(E)$ is exactly of second order in the coupling strength $\mathcal{O}(g^2)$, the Born approximation \cite{CohenTannoudji1992}, where one keeps a finite number of interaction vertices when computing the self-energy, is thus exact. The only approximation that one can further perform is the Markov one, which neglects the energy dependence of the self-energy, $\Sigma_1(E)\approx\Sigma_1(\Delta)$, holding when $\Delta$ lies far from any band edge or sharp feature of $J(\omega)$, i.e., $|\partial _E\Sigma_1(E)|_{E=\Delta}\ll1$. In that case, $G_1(E)$ has a single pole at $z\equiv\tilde \Delta-i\Gamma_1(\Delta)/2$, where the transition is dressed by the Lamb shift $\tilde\Delta=\Delta+\lambda_1(\Delta)$. This approximation then predicts that when the emitter's frequency is deep in the band, the emitter decays exponentially at a rate $\Gamma_1(\Delta)$ into a photon with a Lorentzian spectrum centered around $\tilde \Delta$, with $R_\mu\simeq0$. On the contrary, if the emitter's frequency lies deep in a gap, it does not decay and there is a unique bound state, mostly emitter-like with energy $\epsilon_b\simeq\tilde \Delta$ and residue $R_b\simeq1$. Close to a band edge, the Markov approximation fails and both the bound-state and decay dynamics coexist. As we show next, the single-excitation resolvent $G_1(E)$ and its bound and continuum components $\epsilon_\mu$, $R_\mu$ and $A_{1\rightarrow0}(\omega)$ are the building blocks to solve the two-excitation problem.

\subsection{Two excitations~\label{subsec:two}}

For two excitations, the projected bath excitations are dressed, that is, they contain an emitter component that holds an excitation and keeps interacting with the bath. As a consequence, $\Sigma_2(E)$ contains all orders $\mathcal O(g^{2}+g^4+...)$ in the light-matter coupling and depends on the statistics $\zeta$. It can nevertheless be obtained exactly for $\zeta=0$ and $\zeta=\pm 1$, see Appendices~\ref{app:independent},~\ref{app:bosons} and~\ref{app:Fermions}, reading:
\begin{align}
    \Sigma_2^{(+)}(E)&=\frac{\alpha}{2}\left[E-2\Delta-\frac{1}{G_2^\ell(E)}\right]\ ,\label{eq:Sigma2Kerr}\\
    \Sigma_2^{(0)}(E)&=\alpha\int d\omega\ J(\omega)\,G_1(E-\omega)\ ,\label{eq:selfE2}\\
    \Sigma_2^{(-)}(E)&=\frac{\alpha}{2} \int d\varepsilon d\eta\frac{A_1(\varepsilon)A_1(\eta)}{E-\varepsilon-\eta+i0^+}(\varepsilon-\eta)^2\ ,\label{eq:Sigma2Ferm}
\end{align}
where
\begin{equation}\label{eq:G2Lin}
    G_2^\ell(E)=\frac{i}{2\pi}\int d\omega\ G_1(\omega)\,G_1(E-\omega)
\end{equation}
is the propagator of $\ket{2}$ in the linear model $\hat H_\ell$ of Eq.~\eqref{eq:Hell}. The self-energies thus come from convolutions of single-particle functions, $J(\omega)$, $G_1(\omega)$, $A_1(\omega)$, and in all cases  $\Sigma_2(E)$ is independent of $\chi$. The anharmonicity only enters through the bare energy $\Omega$ in the two-excitation propagator $G_2(E)$, which we can build using Eq.~\eqref{eq:Gn} with the known self energies $\Sigma_2(E)$. For identical bosons, $\Sigma_2^{(+)}(E)$ is built in such way that $G_2(E)\rightarrow G_2^\ell(E)$ is fulfilled for the linear case ($\alpha\rightarrow2$, $\chi\rightarrow0$).

\begin{figure}[tb]
    \centering
    \includegraphics[width=0.99\linewidth]{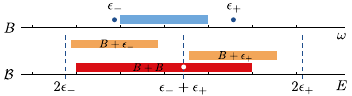}
    \caption{Representation of the two excitation band $\mathcal B$ resulting from a single-excitation finite band $B$ (cyan band) with two bound states out of the continuum $\epsilon_-$ and $\epsilon_+$ (blue dots). It consists on replicas of the single-photon band for each bound state, $B+\epsilon_\pm$ (yellow bands), and by the set of all possible total energies of two bath excitations, $B+B$ (red). Only for a bath of identical bosons, the two-excitation band has a 0D hole at the sum of single-photon bound states frequencies $\epsilon_-+\epsilon_+$, where the decay rate vanishes and a two-excitation BIC can emerge.}
    \label{fig:2ExBand}
\end{figure}

\emph{Decay channels and two-photon band.} The decay rate of $\ket 2$ splits into contributions coming from the decay into the single-excitation bound states and from the decay into the ground state, $\Gamma^{(\zeta)}_2(E)=\sum_\mu\Gamma^{(\zeta)}_{2\rightarrow\mu}(E)+\Gamma^{(\zeta)}_{2\rightarrow0}(E)$, reading:
\begin{align}\label{eq:decay2}
    \nonumber
    \Gamma^{(\zeta)}_{2\rightarrow\mu}(E)&=2\pi\alpha R_\mu
    \begin{cases}
        \dfrac{A_{1\rightarrow0}(E-\epsilon_\mu)}{|G_2^\ell(E)|^2}\\
        J(E-\epsilon_\mu)\\
        A_{1\rightarrow0}(E-\epsilon_\mu)
(E-2\epsilon_\mu)^2    \end{cases}\\
    \Gamma^{(\zeta)}_{2\rightarrow0}(E)&=\pi\alpha\int d\omega\ A_{1\rightarrow0}(\omega)
    \begin{cases}
        \dfrac{A_{1\rightarrow0}(E-\omega)}{|G_2^\ell(E)|^2}\\
        2J(E-\omega)\\
        A_{1\rightarrow0}(E-\omega)(E-2\omega)^2
    \end{cases}
\end{align}
where here and in the following cases the upper (middle) [lower] line corresponds to the different statistics, $\zeta=+1$ ($\zeta=0$) [$\zeta=-1$], respectively. In the $\Gamma_{2\rightarrow\mu}$ channel one photon is emitted while the other excitation remains in the single-excitation bound state $\ket{\epsilon_\mu}$, which we call half-bound, whereas in the $\Gamma_{2\rightarrow 0}$ channel the two photons are emitted. For all statistics the decay rate is thus non-zero in the two-excitation band~\cite{calajo16a}, given by the support of $\Gamma_2(E)$:
\begin{equation}\label{eq:Twophotonband}
    \mathcal B=\bigcup_\mu\,(B+\epsilon_\mu)\ \cup\ (B+B)\ ,
\end{equation}
made of the single-photon band replicas shifted by each bound-state energy, and of the sums of two in-band energies. In Fig.~\ref{fig:2ExBand} we represent the two-excitation band resulting from a single-excitation finite band with a bound state in each gap. Importantly, $\Gamma_{2}(E)$ can be non-zero even if the upper transition lies in the single-photon gap, $E-\Delta\notin B$, as long as $E\in \mathcal B$. In that case, the intermediate state is only virtually populated resulting either in a two-photon emission process if $E\in B+B$ or a half-bound final state if $E\in B+\epsilon_\mu$, noting that $B+B$ and $B+\epsilon_\mu $ can overlap. 

The statistics of the bath modifies these two-photon decay processes in two relevant ways. First, for $\zeta=+1$, $G_2^\ell(E)$ diverges at the sum of two single-photon bound-state energies, $E=\epsilon_\mu+\epsilon_\lambda$, such that $\Gamma^{(+)}_{2\rightarrow 0}(E)$ vanishes at that point even if it lies inside the two-photon band $\epsilon_\mu+\epsilon_\lambda\in B+B$, while $\Gamma^{(+)}_{2\rightarrow\mu}(\epsilon_\mu+\epsilon_\lambda)$ is trivially zero for one or two single-photon bound states, as represented in Fig.~\ref{fig:2ExBand}. As $\Gamma^{(+)}_2(\epsilon_\mu+\epsilon_\lambda)=0$, the pole Eq.~\eqref{eq:Poles} can be fulfilled for that energy, thus we conclude that identical bosonic statistics of the bath enable the emergence of two-excitation BICs with no single photon counterpart. The BIC pole condition will be further discussed later. On the contrary, for $\zeta=0$ and $\zeta=-1$, the convolution in Eq.~\eqref{eq:decay2} washes out any isolated zero of the decay rate, preventing this kind of two-excitation BICs inside $B+B$.

Second, expanding $\Sigma_2(E)$ to $\mathcal{O}(g^4)$ in the light-matter coupling, see Appendix~\ref{app:perturbative}, one notes that the decay rate depends on statistics for higher perturbative orders:
\begin{equation}\label{eq:Gamma2pert}
    \Gamma^{(\zeta)}_2(E)=\alpha\,\Gamma_1(E-\Delta)+\Gamma_{2,\text{dir}}(E)+\zeta\,\Gamma_{2,\text{ex}}(E)+\mathcal{O}(g^6)\ .
\end{equation}
The second order term $\mathcal{O}(g^2)$ is the single excitation decay rate shifted for the upper transition, $\Gamma_1(E-\Delta)$, and does not depend on the statistics.  However, the fourth order $\mathcal{O}(g^4)$ has two contributions that can dominate when the second-order rate vanishes, reading:
\begin{align}\label{eq:Gammaog4}
    \nonumber
    \Gamma_{2,\text{dir}}(E)&=2\pi\alpha\int d\omega\ \frac{J(\omega)J(E-\omega)}{(E-\Delta-\omega)^2}\ ,\\
    \Gamma_{2,\text{ex}}(E)&=2\pi\alpha\int d\omega\ \frac{J(\omega)J(E-\omega)}{(E-\Delta-\omega)(\omega-\Delta)}\,.
\end{align}
Here, $\Gamma_{2,\text{dir}}(E)$ is the direct term independent of the statistics since it describes processes in which two photons of frequency $\omega$ [$E-\omega$] are emitted from the $\ket 2\leftrightarrow \ket 1$ [$\ket 1\leftrightarrow \ket 0$] transitions, respectively, and then reabsorbed by the same transition they came from. The exchange term, $\Gamma_{2,\text{ex}}(E)$, however, describe processes in which the photons are reabsorbed in the opposite order, and thus it is weighted by $\zeta$: it is absent for distinguishable photons, and is added to (subtracted from) the direct one for identical bosons (fermions), respectively. Their sum for $\zeta=+1$ and $E=\Omega$ is the Markov two-photon decay rate usually considered in the literature~\cite{GoeppertMayer1931,BreitTeller1940,Hayat2011}.

 \emph{Long time asymptotics.} At long times, the state has a contribution from each process,
\begin{align}\label{eq:longtime2}
    \nonumber
    \hat U(t)\ket{2}\underset{t\to\infty}{\longrightarrow}&\sum_j\sqrt{\mathcal R_j}\ e^{-i\mathcal E_jt}\ket{\mathcal E_j}\\
    \nonumber
    &+\sum_\mu\int d\omega\ \psi_\mu(\omega)\ e^{-i(\omega+\epsilon_\mu)t}\ket{\omega;\epsilon_\mu}\\
    &+\int d\omega\,d\nu\ \psi(\omega,\nu)\ e^{-i(\omega+\nu)t}\ket{\omega,\nu}\ ,
\end{align}
namely, two-body bound states coming from solutions of Eqs.~\eqref{eq:Poles}-\eqref{eq:residues}, half-bound states with an emitted photon of frequency $\omega$, and two emitted photons of frequencies $\omega$ and $\nu$, with amplitudes given respectively by:
\begin{align}\label{eq:amplitudes}
    \nonumber
    \psi^{(\zeta)}_\mu(\omega)&=\sqrt{\alpha R_\mu J(\omega)}
    \begin{cases}
        \mathcal T(\omega+\epsilon_\mu)\,G_1(\omega)\\
        G_2(\omega+\epsilon_\mu)\\
        G_2(\omega+\epsilon_\mu)G_1(\omega)(\omega-\epsilon_\mu)
    \end{cases},\\
    \psi^{(\zeta)}(\omega,\nu)&=\sqrt{\alpha J(\omega)J(\nu)}
    \begin{cases}
        \mathcal T(\omega+\nu)\,G_1(\omega)\,G_1(\nu)\\
        G_2(\omega+\nu)\,G_1(\nu)\\
        G_2(\omega+\nu)G_1(\omega)G_1(\nu)(\omega-\nu)
    \end{cases}
\end{align}
where 
\begin{equation}\label{eq:T(E)}
    \mathcal T(E)\equiv\frac{ G_2(E)}{G_2^\ell(E)}=\frac{1}{\frac{\alpha}{2}-\left[\chi-(E-2\Delta)\left(1-\frac{\alpha}{2}\right)\right]G_2^\ell(E)}\ .   
\end{equation}
For $\zeta=+1$, $\ket{\omega;\epsilon_\mu}\equiv\hat a_\omega^\dagger\hat \epsilon_\mu^\dagger\ket{\text{vac}}$ \footnote{Here, $\hat \epsilon_\mu^\dagger=\sqrt{R_\mu}\left[\hat b^\dagger+\int d\omega \frac{\sqrt{J(\omega)}}{\epsilon_\mu-\omega}\hat a_\omega^\dagger\right]$ is the single excitation operator creating a bound excitation.} and  $\ket{\omega,\nu}\equiv\ket{\nu,\omega}\equiv\hat a_\omega^\dagger\hat a_\nu^\dagger\ket {\text{vac}}$, and thus the integral in Eq. \eqref{eq:longtime2} is restricted to $\omega>\nu$ to avoid double counting. The two-photon amplitude is the symmetric product of two single-photon amplitudes of Eq.~\eqref{eq:longtimesingle}, i.e., the output of the linear model, times $\mathcal T(E)$, which plays the role of a photon-photon interaction vertex correction factor induced by the nonlinearity of the emitter, reaching unity in the linear case ($\alpha=2$, $\chi=0$). For $\zeta=0$, $\ket{\omega;\epsilon_\mu}\equiv\ket{ \omega}_u\otimes\ket{\epsilon_\mu}_l$ and  $\ket{\omega,\nu}\equiv\ket{\omega}_u\otimes\ket{\nu}_l$, such that $\omega$ ($\nu$) is the photon emitted from the upper (lower) transition. For identical fermions, $\zeta=-1$, $\ket{\omega;\epsilon_\mu}\propto(\hat a_\omega^\dagger\hat \epsilon_\mu^\dagger-\hat \epsilon_\mu^\dagger\hat a_\omega^\dagger)\ket{\text{vac}}$ and $\ket{\omega,\nu}\propto(\hat a_\omega^\dagger\hat a_\nu^\dagger-\hat a_\nu^\dagger\hat a_\omega^\dagger)\ket{\text{vac}}$ are the Slater determinants constructed from the single excitation wavefunctions and the integral is also restricted to $\omega>\nu$ to avoid double counting. The factor $(\omega-\nu)$ results in the Pauli exclusion of the emitted field.

\emph{Perturbative decay regimes.} Evaluating Eq.~\eqref{eq:amplitudes}, using the lowest non-zero perturbative rates Eq.~\eqref{eq:Gamma2pert}, we can calculate the asymptotic wavepacket forms in the different decay regimes far from the band edges \footnote{When $\delta$ and $\Delta$ are far from the single-photon band $B$ edges, and $\Omega$ far from the edges/divergencies of the two-photon band $\mathcal B$.}, where we can do a Markov approximation evaluating $\Sigma_n(E)\approx\Sigma_n(E_n)$. For example, when both the upper and lower transitions lie deep in the single-photon band, $\delta,\Delta\in B$, the emitter decays sequentially with single photon rates $\alpha\Gamma_{1}(\delta)$, $\Gamma_1(\Delta)$ into a two-photon wavepacket which reads:
\begin{align}\label{eq:Sequential}
    \nonumber
    \psi^{(\zeta)}(\omega,\nu)\simeq& \frac{1}{2\pi}\frac{\sqrt{\alpha\Gamma_1(\delta)\Gamma_1(\Delta)}}{\omega+\nu-\tilde \Omega+i\alpha\Gamma_1(\delta)/2}\frac{1}{\nu-\tilde \Delta+i\Gamma_1(\Delta)/2}\\
    &+\zeta\ (\omega\leftrightarrow\nu)\ ,
\end{align}
where the total energy and lower transition are dressed by the second order Lamb shifts $\tilde \Omega =\Omega+\alpha\lambda_1(\delta)$, $\tilde \Delta =\Delta+\lambda_1(\Delta)$. 

When the lower transition lies deep in a gap, $\Delta\notin B$, with a unique single-photon bound state $\epsilon_b$ of residue $R_b\rightarrow1$, the resulting process is a Markovian half-bound state, that is state composed by an emitter-like $\ket{1}$ single-excitation bound state and a single emitted photon:
\begin{equation}\label{eq:halfbound}
    \psi_b(\omega)\simeq \sqrt{\frac{\alpha\Gamma_1(\delta)}{2\pi}}\frac{1}{\omega-\tilde \delta+i\alpha\Gamma_1(\delta)/2}\ ,
\end{equation}
where the dressed upper transition reads $\tilde \delta=\tilde \Omega-\tilde \Delta$.

When the upper transition is in the gap, $\delta=\Omega-\Delta\notin B$, but the two-photon channel is open, $\Omega\in B+B$, the emitter decays through the virtual two-photon process of fourth-order $\mathcal{O}(g^4)$, with the statistics-dependent Markovian rate $\Gamma^{(\zeta)}_{2,\mathcal O(g^4)}(\Omega)=\Gamma_{2,\text{dir}}(\Omega)+\zeta\,\Gamma_{2,\text{ex}}(\Omega)$ of Eq.~\eqref{eq:Gammaog4}. The emitted wavepacket in that situation reads:
\begin{equation}\label{eq:psivirtual}
    \psi^{(\zeta)}(\omega,\nu)\simeq g^{(\zeta)}_2(\omega,\nu)\frac{1}{\omega+\nu-\tilde \Omega+i\Gamma^{(\zeta)}_{2,\mathcal O(g^4)}(\Omega)/2}\,,
\end{equation}
assuming the decay into the half-bound band can be neglected, either because the lower transition is deep in-band $\Delta\in B$ ($R_b\rightarrow 0$), or because the total energy is not in the half-bound band $\Omega\notin B+\epsilon_b$. The Lamb shift dressing $\tilde \Omega$ is still dominated by the second order $\mathcal{O}(g^2)$, far from the two-photon band-edge. We write the emission in terms of an effective two-photon spectral coupling:
\begin{equation}
    g^{(\zeta)}_2(\omega,\nu)\simeq\sqrt{\alpha J(\omega)J(\nu)}\left[\frac{1}{\nu-\Delta}+\zeta\frac{1}{\omega-\Delta}\right]\ ,
\end{equation}
which is equivalent to the one assumed in effective models of two-photon emission~\cite{Alushi23}.

Finally if the total energy is deep in the two-photon gap, $\Omega\notin\mathcal B$, it does not decay and the two excitations remain in an emitter-like $\ket{2}$ two-photon bound state.

\emph{Two-body bound states.} In general, beyond the Born-Markov approximation, the two excitations can remain in the bound state(s) of $\ket{2}$ obtained from the solution of the pole Eq.~\eqref{eq:Poles} for $n=2$. The solutions with energies lying outside $\mathcal B$ are two-body bound states outside the continuum in which both photons remain localized around the emitter, noting that there could be more than one for fixed parameters. For identical bosons there is, in addition, the possibility of a BIC at the zero of $\Gamma^{(+)}_2(E)$, $E=\epsilon_\mu+\epsilon_\lambda$ shown in Fig. \ref{fig:2ExBand}, as discussed before. Since the propagator of the linear system $G_2^\ell(E)$ has a pole there, the non-linear one $G_2(E)$ inherits it and becomes a true two-body BIC if, and only if, the energy falls inside the continuum-continuum band and the nonlinearity $\chi$ satisfies the pole condition:
\begin{align}\label{eq:BicCondition}
    \nonumber
    \mathcal E_\text{BIC}&=\epsilon_\mu+\epsilon_\lambda\in B+B\ ,\\
    \chi_\text{BIC}&=\left(1-\frac{\alpha}{2}\right)\left(\mathcal E_\text{BIC}-2\Delta\right)\ ,
\end{align}
with residue
\begin{equation}\label{eq:TwoBICres}
    \mathcal R_\text{BIC}=\left[1+\frac{\alpha}{2}\left(\frac{1}{(2-\delta_{\mu\lambda})R_\mu R_\lambda}-1\right)\right]^{-1}\ .
\end{equation}

Finally, let us note that one can obtain the integrated probability of each of the decay processes into bound, half-bound and ground state from Eq.~\eqref{eq:An}, whose continuous part splits accordingly as
\begin{align}\label{eq:probs}
    \nonumber
    A_{2\rightarrow \mu/0}(E)&=\frac{1}{2\pi}\Gamma_{2\rightarrow \mu/0}(E)\,|G_2(E)|^2\ ,\\
    P_{2\rightarrow \mu/0}&=\int dE\ A_{2\rightarrow \mu/0}(E)\ ,
\end{align}
such that $\sum_j\mathcal R_j+\sum_\mu P_{2\rightarrow\mu}+P_{2\rightarrow0}=1$. In Sec.~\ref{sec:Examples}, we will use these process probabilities to map the different decay regimes.

\section{Paradigmatic examples}\label{sec:Examples}

We now apply the framework and exemplify the general results of Sec.~\ref{sec:formalism} to the three baths introduced in Sec.~\ref{sec:model}: the quadratic dispersion (Sec.~\ref{subsec:quadratic}), the coupled-cavity array (Sec.~\ref{subsec:TB}), and the giant atom (Sec.~\ref{subsec:giant}), each of which isolates a different aspect of the two-excitation physics. In all cases, we characterize the decay of the doubly-excited emitter through the two-excitation self-energy, the spectral functions of its decay channels, and the resulting asymptotic state, as a function of the transition frequencies $\Delta$ and $\delta$. Throughout, we compare on an equal footing baths of distinguishable particles ($\zeta=0$), identical bosons ($\zeta=+1$), and identical fermions ($\zeta=-1$).

\subsection{Quadratic dispersion semi-infinite band}\label{subsec:quadratic}

\begin{figure*}[tb]
    \centering
    \includegraphics[width=\linewidth]{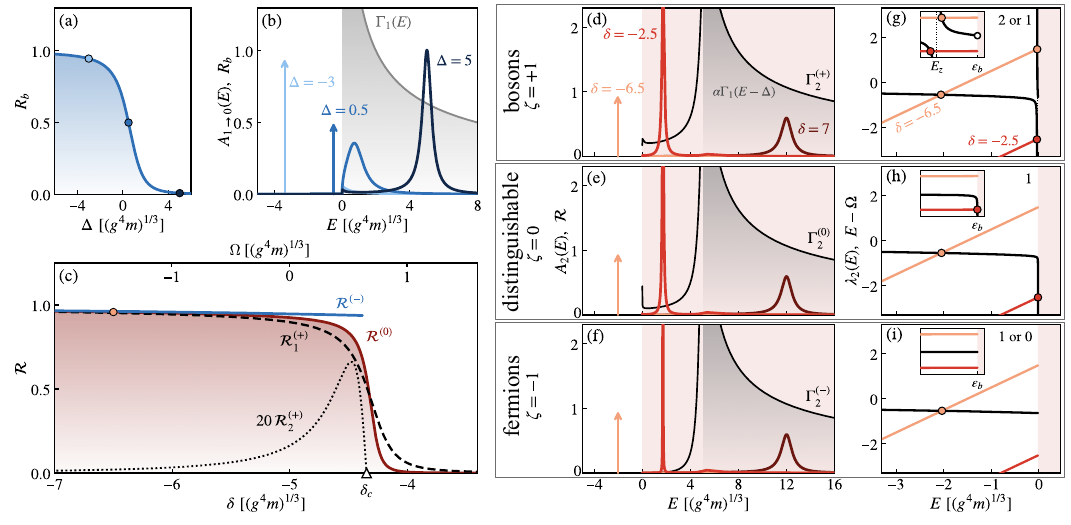}
    \caption{(a) Residue $R_b$ of the single-excitation bound state as a function of $\Delta$. (b) Single-excitation spectral function $A_{1\rightarrow 0}(E)$ for several $\Delta$ (colored lines, as labeled), together with the decay rate $\Gamma_1(E)$ (gray). Vertical arrows represent the bound state, placed at its energy $\epsilon_b$ and with height $R_b$. (c) Residues of the two-body bound states as a function of $\Omega$ and its associated $\delta\equiv\Omega-\Delta$ for $\Delta=5(g^4m)^{1/3}$ and $\alpha=2$: $\mathcal{R}^{(0)}$ for independent baths (solid red); $\mathcal{R}^{(+)}_1$ (dashed) and $\mathcal{R}^{(+)}_2$ (dotted, multiplied by 20) for the two bound states of identical bosons and $\mathcal R^{(-)}$ (blue) for fermions. The triangle marks the value below which a new bound state appears for fermions $\delta_c^{(-)}$ and a second one for bosons $\delta_c^{(+)}$, which for the chosen parameters coincide $\delta_c\approx\delta_c^{(+)}\approx \delta_c^{(-)}$. (d-f) Two-excitation spectral function $A_2(E)$ for the same $\Delta$ and $\alpha$, and for three values of $\delta$ (colored lines, as labeled) in the cascaded (red), virtual (orange) and bound-state (yellow) regimes, for each statistics as labelled. Black lines are the exact decay rates $\Gamma_2^{(\zeta)}(E)$, the gray area is the second-order rate $\alpha\Gamma_1(E-\Delta)$, and the red shading indicates the two-photon band $\mathcal{B}$. Vertical arrows represent the two-body bound states. (g-i) Lamb shift $\lambda_2^{(\zeta)}$ corresponding to (d-f), for each statistics as labeled, showing the bound states appearing at the crossing with the diagonal line $E-\Omega$, for the two values of $\delta$ labeled. Energies and decay rates are in units of $(g^4m)^{1/3}$, and spectral functions in units of its inverse.} 
    \label{fig:2}
\end{figure*}

We start with the quadratic dispersion spectral density of Eq.~\eqref{eq:sqrtDOS}, whose single-excitation self-energy computed from Eq.~\eqref{eq:SingleExcSelf} reads:
\begin{equation}\label{eq:Sigma1quad}
    \Sigma_1(E)=-i g^2\sqrt{\frac{m}{2E}}\ .
\end{equation}
Therefore, the emitter decays with a rate $\Gamma_1(E)=g^2\sqrt{2m/E}$ inside the band, $E>0$, without Lamb shift, whereas in the gap, $E<0$, the decay rate vanishes and $\lambda_1(E)=-g^2\sqrt{m/(2|E|)}$. Since this Lamb shift diverges at the band edge, the pole Eq.~\eqref{eq:Poles} always has a solution in the gap, i.e., there is a single bound state for any $\Delta$, with energy $\epsilon_b<0$ and residue $R_b$ given by
\begin{equation}\label{eq:boundquad}
    \epsilon_b=\Delta-g^2\sqrt{\frac{m}{-2\epsilon_b}}\ ,\qquad R_b=\frac{2\epsilon_b}{3\epsilon_b-\Delta}\ .
\end{equation}
Figure~\ref{fig:2}(a) shows this residue as a function of $\Delta$. When the transition lies deep in the gap, $\Delta\ll(g^4m)^{1/3}$, the bound state is mostly $\ket 1$-emitter-like, $\epsilon_b\simeq\Delta$ and $R_b\simeq 1$, whereas deep in the band, $\Delta\gg(g^4m)^{1/3}$, it approaches the band edge and decouples from the emitter, $\epsilon_b\simeq-g^4m/(2\Delta^2)$ with $R_b\simeq g^4m/\Delta^3$, so that the emitter decays almost completely. The same crossover is seen in the spectral function $A_{1\rightarrow 0}(E)$ of Fig.~\ref{fig:2}(b): deep in the band it is a Lorentzian of width $\Gamma_1(\Delta)$ centered at $\Delta$, which broadens and becomes asymmetric as $\Delta$ approaches the band edge, while its weight is progressively transferred to the bound state. This takes place for $|\Delta|\lesssim(g^4m)^{1/3}$, when the transition is no longer in the Markov regime. The closed-form expressions of the spectral function and of the exact time evolution in this regime are given in Appendix~\ref{app:quadratic}.

To understand the two-excitation analogue of this crossover, one must first notice that the two-photon band defined in Eq.~\eqref{eq:Twophotonband} for this spectral density extends to $\mathcal{B}=(\epsilon_b,\infty)$, since the half-bound band $B+\epsilon_b=(\epsilon_b,\infty)$ contains the two-photon one, $B+B=(0,\infty)$, because $\epsilon_b<0$. This implies that, for this semi-infinite band, there will always be some decay into the single-photon bound state competing with two-photon emission for $E>0$, even if negligible when $\Delta\gg(g^4m)^{1/3}$ as $R_b\rightarrow0$. Moreover, for the two-excitation energy $\Omega$ to be inside the two-photon band, i.e., $\Omega>0$, with the upper transition outside the single-photon band, $\delta<0$, the lower must be in band $\Delta>0$, resulting in some unavoidable single-photon resonances, which can also be suppressed by detuning them.

We start by analyzing this two-excitation crossover by fixing the lower transition deep in the band, i.e., $\Delta=5(g^4m)^{1/3}$, and plotting in Figs.~\ref{fig:2}(d-f) the two-photon spectral function $A_2(E)$ including the bound states, $\mathcal R_j$, as in Eq. \eqref{eq:An}, for several upper transition frequencies $\delta$ (in different colors) and for different statistics in the different panels: identical bosons (d), distinguishable particles (e), and identical fermions (f). In all panels, we also plot the exact decay rates $\Gamma_2^{(\zeta)}(E)$ obtained from the imaginary part of the two-photon self-energy (in black), and indicate with the red [gray] shaded regions the energies where the two-photon band extends [and where the second order decay rate $\alpha\Gamma_1(E-\Delta)$ is dominant]. Irrespective of the statistics, the behaviour of the two-photon spectral function is similar. When the upper transition lies deep in the single-photon band, $\delta>0$, the second-order $\mathcal{O}(g^2)$ rate dominates and $A_2(E)$ is a Lorentzian of width $\alpha\Gamma_1(\delta)$ centered at $\Omega$, as the upper bare transition is in a Markov regime. When the upper transition enters the single-photon gap, $\delta<0$, while the total energy remains inside the two-photon band $\Omega>0$, the spectral function is still a Lorentzian centered at $E\simeq\tilde \Omega$, where $\tilde \Omega\approx\Omega+\alpha\lambda_1(\Omega-\Delta)$ is the dressed two-excitation energy due to the non-zero $\mathcal{O}(g^2)$ Lamb shift \footnote{Higher order $\mathcal O(g^4)$ corrections for the Lamb shift $\lambda_2(E)$ become relevant for $\delta$ closer to the gap of $B$ or $\Omega$ closer to the gap of $\mathcal B$.}. However, unlike in the previous regime, the Lorentzian is much narrower and its width depends on the statistics, being the broadest [thinnest] for bosonic [fermionic] bath. The reason is that in this regime the second-order rate vanishes and thus the statistics-dependent $\mathcal{O}(g^4)$ processes of Eq.~\eqref{eq:Gamma2pert} dominate.  Finally, when the resonance leaves the two photon band, $\Omega<0$, the spectral function is dominated by the delta-bound-state contribution, which we plot in yellow, and which behavior deserve a separate study.

In Fig.~\ref{fig:2}(c), we start analyzing the two-body state physics by plotting the residues associated with the bound-state solutions of Eq.~\eqref{eq:Poles} for the different baths: identical bosons (in dashed/dotted black), distinguishable particles (solid red), and identical fermions (solid blue). The noteworthy observation is that the number of two-body bound states does depend on the statistics: identical bosons can have two or one depending on $\delta$, distinguishable particles always have a single one, whereas the fermionic statistics leads to a sharp crossover with a critical $\delta^{(-)}_c$ where the two-body bound state disappears.

This statistics-dependent behaviour can be understood by analyzing the two-photon Lamb shift $\lambda_2^{(\zeta)}(E)$ close to the two-photon band-edge since the bound-states are the solutions of $E-\Omega=\lambda_2^{(\zeta)}(E)$ with $E\notin \mathcal{B}$. This is what we plot in solid black lines in Figs.~\ref{fig:2}(g-i), for the different baths, together with colored solid lines of $E-\Omega$ for different $\delta$, whose crossing with $\lambda^{(\zeta)}_2(E)$ give the bound states. For identical bosons, $\zeta=+1$, one can observe in Fig.~\ref{fig:2}(g) that the two-photon Lamb shift from Eq.~\eqref{eq:Sigma2Kerr} remains finite at the two-photon band-edge $\epsilon_b$ while diverges at an intermediate energy $E_z\in (2\epsilon_b,\epsilon_b)$ where $G_2^\ell(E)$ vanishes. The divergence at $E_z$ is due to the two-photon bound state of the Hamiltonian with $\ket{2}$ projected out (see Appendix \ref{app:projection}). Note that such projected Hamiltonian corresponds to a two-level emitter coupled to a bath of identical bosons, and thus $E_z$ correspond to the energies of the two-photon bound states of a two-level system predicted in Refs. \cite{calajo16a,Shi2016}. This in-gap divergence splits the bound-state solution into two branches: one two-photon bound state below $E_z$, which exists for any $\chi$, and a second one between it and the edge of $\mathcal{B}$, which emerges from the edge when the energy nonlinearity is more attractive than a critical value,
\begin{equation}\label{eq:chic}
    \chi<\chi^{(+)}_c=\left(1-\frac{\alpha}{2}\right)(\epsilon_b-2\Delta)+\frac{\alpha}{2\,G_2^\ell(\epsilon_b)}\ ,
\end{equation}
given by the Lamb-shift condition at the edge of the two-photon band, $\epsilon_b-2\Delta-\chi_c^{(+)}=\lambda_2^{(+)}(\epsilon_b)$.
The condition for the nonlinearty corresponds to a condition for the upper transition, $\delta<\delta_c^{(+)}=\Delta+\chi_c^{(+)}$, marked in Fig.~\ref{fig:2}(c) with a triangle. Approximating the Lamb-shift by the first order correction, it leads to the approximate condition $\delta_c^{(+)}\approx\epsilon_b-\Delta-\alpha\lambda_1(\epsilon_b-\Delta)$, valid when $\Delta\gg(g^4m)^{1/3}$. However, we note that the residue associated to this additional bound state is generally small, as we observe in Fig.~\ref{fig:2}(c), where such bound-state residue reaches at most $0.03$ for the parameters chosen in that figure.

For distinguishable bath excitations, see Fig.~\ref{fig:2}(h), the Lamb shift now diverges exactly at the edge $\epsilon_b$ of the half-bound band. Thus, $E-\Omega$ always crosses once $\lambda_2^{(0)}(E)$ irrespective of $\delta$, like in the single-excitation counterpart of Fig.~\ref{fig:2}(a). The crossover is therefore similar, showing a smooth transition between $\mathcal{R}^{(0)}=1\rightarrow 0$, which is sharper due to a sharper divergence of $\lambda_2^{(0)}(E)$ with respect to its single-excitation counterpart.

Finally, for identical fermions, the Lamb shift also has only one branch and does not diverge at the edge of $\mathcal B$ [Fig. \ref{fig:2}(i)]. This finite value leads to a single two-photon bound state which disappears when the resonance crosses the two-photon band-edge, at $\delta>\delta^{(-)}_c=\epsilon_b-\Delta-\lambda_2^{(-)}(\epsilon_b)$, given by the Lamb-shift condition. This is similar to what happens, e.g., for a single-excitation in three-dimensional baths with $k^2$ dispersion~\cite{NavarreteBenlloch2011,GonzalezTudela2018d}. Approximating the Lamb-shift by the first order correction valid for $\Delta\gg(g^{4}m)^{1/3}$ gives the same condition as for the appearance of a second bound state for bosons, $\delta_c^{(-)}\approx\epsilon_b-\Delta-\alpha\lambda_1(\epsilon_b-\Delta)$.

\begin{figure*}[tb]
    \centering
    \includegraphics[width=0.99\linewidth]{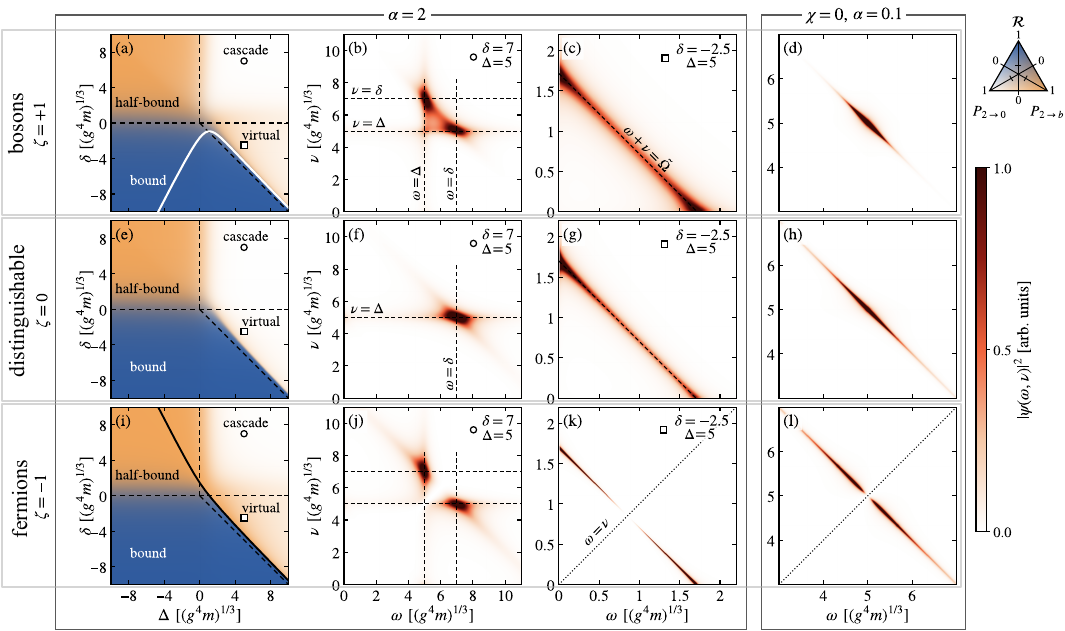}
   \caption{(a,e,i) Long-time probabilities of the doubly-excited emitter coupled to a quadratic dispersion, as a function of the lower and upper transition frequencies, $\Delta$ and $\delta$, for $\alpha=2$, for different statistics as labeled. The color mixes the three possible outcomes according to the ternary legend: remaining in a two-body bound state, $\mathcal{R}=\sum_j\mathcal{R}_j$ (blue), emitting one photon and leaving a single-excitation bound state, $P_{2\rightarrow b}$ (orange), and emitting two photons, $P_{2\rightarrow 0}$ (white). The white solid line in (a) is the frontier below which a second two-photon bound state appears, and the black line in (i) the frontier above which no two-body bound states exist. (b-d,f-h,j-l) Two-photon component of the asymptotic state, $|\psi(\omega,\nu)|^2$ for $\Delta=5(g^4m)^{1/3}$. (b,f,j) Cascaded regime for different statistics. Horizontal and vertical dashed lines indicate the lower and upper transition frequencies, $\Delta$ and $\delta$. (c,g,k) Virtual two-photon regime, where the photons are anticorrelated in frequency; the dashed line indicates $\omega+\nu\sim\tilde\Omega$, with $\tilde\Omega\approx\Omega+\alpha\lambda_1(\delta)$ the dressed total energy. (d,h,l) Emitter with only the coupling nonlinearity, $\chi=0$ and $\alpha=0.1$, where the photons are anticorrelated in frequency along $\omega+\nu\sim2\Delta$. The color scale is normalized independently to the 99.6th percentile in each panel. Frequencies are in units of $(g^4m)^{1/3}$.}
\label{fig:3}
\end{figure*}

Figures~\ref{fig:3}(a,e,i) extend this analysis to the whole $(\Delta,\delta)$ plane by showing together the long-time probabilities of Eq.~\eqref{eq:probs} calculated exactly for the three different bath statistics for a situation with $\alpha=2$. The conditions $\Delta=0$, $\delta=0$ and $\Omega=0$ (in dashed black lines) separate qualitatively four regimes for all baths. The first regime is the bound-state dominated region, which appears when the two-body bound-states residues sum $\mathcal{R}^{(\zeta)}=\sum_j\mathcal R_j^{(\zeta)}\approx 1$ (represented by blue). This regime occurs approximately when both the single and two-photon transitions are closed ($\delta,\Omega<0$) and thus the emitter remains mostly in $\ket 2$, overlapping with one or two bound-states depending on the bath statistics and parameter regime. To make clear the number of bound-states contributing to the dynamics we also plot for the identical bosons in panel (a) [fermions in panel (i)] in solid white [black] lines the frontiers of $\delta_c^{(+)}$ [$\delta_c^{(-)}$] where the second [only] bound state appears. In the distinguishable case, we do not plot any line because a single two-body bound state survives for all parameter regimes. 

The second noteworthy region is the half-bound dominated one defined by $P_{2\rightarrow b}\approx 1$ (represented by  orange). This regime appears mostly when the lower transition lies in the single-photon gap and the upper one in the band $(\delta>0,\Delta<0)$. In that case, the emitter emits a single photon and ends in the single-excitation bound state.

When both single-excitation transitions lie in the band $(\delta>0,\Delta>0)$ or when the upper one lies in the gap but the total energy is in the two-photon band $(\delta<0$ but $\Omega>0$), the emitter is expected, within a Markov description, to decay completely to $\ket 0$, yielding $P_{2\rightarrow0}\approx 1$ (represented by white). In the former case, which represents the standard cascaded regime, this is what happens for all statistics where $P_{2\rightarrow 0}\approx 1$ for all baths. In the latter case, corresponding to the virtual two-photon emission regime, the probability associated to the half-bound channel is larger for the bath of identical particles than for the distinguishable one. This difference can be attributed to the exchange processes, which are absent for a bath of distinguishable particles. In all cases, the virtual two-excitation emission is only free of half-bound amplitude as the lower transition is set very deep in the band, $\Delta\gg(g^4m)^{1/3}$, so that $R_b\rightarrow0$.

Apart from this quantitative difference in the asymptotic probabilities, the regimes with two emitted excitations differ qualitatively in the two-excitation amplitude of Eq.~\eqref{eq:amplitudes}, which we also plot in Fig.~\ref{fig:3} for the parameters indicated with circle and square markers, in panels (a,e,i). In the cascaded regime [Figs.~\ref{fig:3}(b,f,j)], each photon is emitted around its transition frequency, $\nu\sim\Delta$ and $\omega\sim\delta$, with the bosonic (fermionic) wavepacket being (anti-)symmetrized, as in Eq.~\eqref{eq:Sequential}. In the virtual two-excitation emission regime [Figs.~\ref{fig:3}(c,g,k)], when the single-photon resonances are out of reach, the amplitude is well described by Eq.~\eqref{eq:psivirtual}. The excitations are thus emitted with a narrow linewidth in total energy given by Eq.~\eqref{eq:Gammaog4} around the dressed energy $E\sim\tilde\Omega$, and the individual photon frequencies are anti-correlated to satisfy $\omega+\nu\simeq\tilde\Omega$, leading to a broad range of single-photon frequencies, as in Fig.~\ref{fig:3}(c,g,k). For completeness, we also plot in Figs.~\ref{fig:3}(d,h,l) a situation where the emitter energies are linear, $\chi=0$, but $\alpha\neq 2$, to show that anti-correlations can also appear without energy nonlinearity. In particular, we take $\alpha=0.1$, where the upper level is long lived since $\Sigma_2(E)\propto\alpha$, leading to a small linewidth in total energy around $E=\omega+\nu\sim 2\Delta$, with each individual photon frequency being anti-correlated, departing from the product state predicted for identical bosons with $\alpha=2$ while satisfying energy conservation. This effect, however, is not due to the bath structure or any non-Markovianity, and the emitted photons are not broad-band as the previously described effect. 

\begin{figure}[tb]
    \centering
    \includegraphics[width=\linewidth]{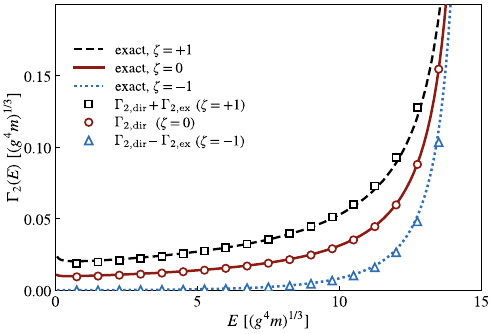}
    \caption{Two-photon decay rate $\Gamma_2(E)$ for the quadratic band with $\Delta=15(g^4m)^{1/3}$ and $\alpha=2$, in the window $0<E<\Delta$ where the two-photon decay is virtual. Lines are the exact rates for independent baths ($\zeta=0$, solid red) and identical bosons ($\zeta=+1$, dashed black)  and fermions ($\zeta=-1$, dotted blue), and markers the fourth-order results $\Gamma_{2,\text{dir}}+\zeta\,\Gamma_{2,\text{ex}}$ for $\zeta=0$ (circles), $\zeta=+1$ (squares) and fermions, $\zeta=-1$ (triangles). Energies are in units of $(g^4m)^{1/3}$.}
    \label{fig:4}
\end{figure}

To further evidence the impact of statistics in the two-excitation virtual emission regime beyond the emitted wavefunctions, we plot in Fig.~\ref{fig:4} the exact decay rate (lines) obtained from the imaginary part of two-photon self-energies of Eqs.~\eqref{eq:Sigma2Kerr}-\eqref{eq:Sigma2Ferm} for the bosonic (black), distinguishable (red), and fermionic (blue) statistics. As already noted in Sec.~\ref{sec:formalism}, the difference observed in this figure can be explained by noting that the second-order term of the decay rate vanishes in that regime, so that the rate is dominated by the direct and exchange $\mathcal{O}(g^4)$ processes of Eq.~\eqref{eq:Gamma2pert}, which for this quadratic band-edge can be calculated to be:
\begin{align}\label{eq:G4quad}
    \nonumber
    \Gamma_{2,\text{dir}}(E)&=\frac{\alpha g^4m\,(2\Delta-E)}{2\,[\Delta(\Delta-E)]^{3/2}}\ ,\\
    \Gamma_{2,\text{ex}}(E)&=\frac{2\alpha g^4m}{(2\Delta-E)\sqrt{\Delta(\Delta-E)}}\ ,
\end{align}
for $0<E<\Delta$ with $\Delta>0$. In Fig.~\ref{fig:4} we plot in colored markers the result of such perturbative prediction showing how $\Gamma_{2,\text{dir}}+\zeta\Gamma_{2,\text{ex}}$ reproduces the exact rates for all statistics, except close to the band edges where the perturbative expansion fails. For $E\rightarrow0$, $\Gamma_\text{2,dir}(E){\rightarrow}\Gamma_\text{2,ex}(E)$. Thus, identical bosons for $\Omega\sim0$ decay twice as fast as distinguishable photons, whereas for fermions, the rate is suppressed due to Pauli exclusion principle because the energy-conserving output photon frequencies are constrained to the same mode $\omega,\nu\rightarrow0$.

\subsection{Coupled-cavity array finite band~\label{subsec:TB}}

We now consider the finite-band spectral density appearing in nearest-neighbour coupled-cavity array implementations of Eq.~\eqref{eq:CCA}. Its band, $B=(-2t,2t)$, has two edges with the same divergence as that of the quadratic band, so that close to either of them one recovers the phenomenology of Sec.~\ref{subsec:quadratic}. For this reason, we focus on the new parameter regimes and phenomena that appear due to the presence of a finite bandwidth, namely, i) a window of energies in which the emitter can only decay by virtual two-photon emission and ii) a regime in which a two-photon bound state in the continuum emerges. We start from the single-excitation sector whose self-energy, using Eq.\eqref{eq:SingleExcSelf}, reads
\begin{equation}\label{eq:Sigma1TB}
    \Sigma_1(E)=\frac{g^2}{\sqrt{E+2t}\,\sqrt{E-2t}}\ ,
\end{equation}
with an associated decay rate $\Gamma_1(E)=2g^2/\sqrt{4t^2-E^2}$ without Lamb shift inside the band, and a Lamb shift $\lambda_1(E)=\text{sign}(E)\,g^2/\sqrt{E^2-4t^2}$ without decay outside it. Since the latter diverges at both band edges, the pole Eq.~\eqref{eq:Poles} has one solution in each gap for any $\Delta$, i.e., there are two bound states, $\epsilon_-<-2t$ and $\epsilon_+>2t$, given by
\begin{align}\label{eq:boundTB}
    \nonumber
    \epsilon_\pm&=\Delta\pm\frac{g^2}{\sqrt{\epsilon_\pm^2-4t^2}}\ ,\\
    R_\pm&=\frac{\epsilon_\pm^2-4t^2}{2\epsilon_\pm^2-\Delta\epsilon_\pm-4t^2}\ ,
\end{align}
whose weights depend on the position of $\Delta$ and on the ratio $g/t$ [see App.~\ref{app:TB} for complete derivations of the remaining closed-form expressions for this bath].

\begin{figure}[tb]
    \centering
    \includegraphics[width=\linewidth]{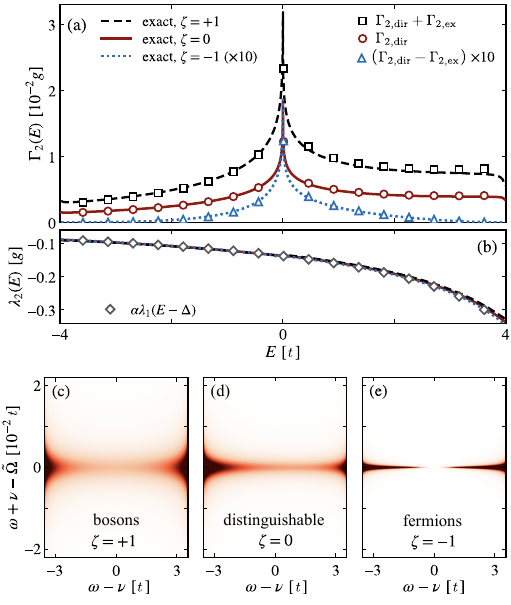}
    \caption{Two-photon emission window of the coupled-cavity array, for $t=2g$, $\Delta=15g$ and $\alpha=2$, such that placing $\Omega$ in the energy window $E\in B+B=(-4t,4t)$, the decay is dominated by two-photon virtual processes, as both bare $\delta,\Delta$ transitions lie in a single-photon gap. (a) Two-photon decay rate $\Gamma_2(E)$ within the two-photon band $B+B$. Lines are the exact rates for independent baths in solid red; and identical bosons  (fermions) in dashed black (dotted blue, multiplied by a factor $10$), and markers the fourth-order results  for independent (circles), identical bosons (squares), and fermions (triangles). (b) Lamb shift $\lambda_2(E)$ for the same parameters and line styles, compared with the second-order result $\alpha\lambda_1(E-\Delta)$ (diamonds). (c-e) Two-photon component of the asymptotic state, $|\psi(\omega,\nu)|^2$, for $\Omega=g$ for different statistics as labeled; as a function of the frequency difference $\omega-\nu$ and of the total frequency $\omega+\nu$ measured from the dressed two-excitation energy $\tilde\Omega\simeq\Omega+\alpha\lambda_1(\delta)$. Note the different scales of the two axes: the photons are emitted over the whole band, anti-correlated in frequency with a small bandwidth in total energy. The color scale is normalized independently to the 99th percentile in each panel.}
    \label{fig:6}
\end{figure}

\emph{Virtual two-photon regime.} The first difference with respect to the semi-infinite quadratic band regarding two-excitation phenomena is that one can choose a configuration in which both single-excitation processes are suppressed and two-excitation virtual processes enhanced. This configuration can be obtained by placing the upper and lower transition deep in the opposite single-photon band-gaps, e.g., $\Delta> 2t$ and $\delta\equiv \Omega-\Delta<-2t$, while enforcing the two-excitation energy to lie inside the two-photon band, $-4t<\Omega<4t$, where the second-order rate of $\Gamma_2^{(\zeta)}(E)$ of Eq.~\eqref{eq:Gamma2pert} vanishes,  for $E\in B+B=(-4t,4t)$. To evidence that, we compare in Fig.~\ref{fig:6}(a) the exact decay rates for all statistics (in colored lines) with the analytical formulas of the $\mathcal{O}(g^4)$ terms obtained doing the integrals of Eq.~\eqref{eq:Gammaog4}. There, we observe that the decay rate of the identical bosons bath is twice that of the distinguishable particles one, and that the exact fermion decay rates are heavily suppressed.

Beyond the statistics dependence of the decay rate, we also observe a noteworthy enhancement of the decay at $E=0$, that is, when the two excitations can be emitted at opposite band edges. In the limit $|\Delta|\gg2t$, the convolution integral for the direct and exchange $\mathcal{O}(g^4)$ processes [Eq. \eqref{eq:Gammaog4}] simplifies [see App. \ref{app:TB}] and we obtain the closed form: 
\begin{equation}\label{eq:G4TB}
    \Gamma_{2,\text{dir}}(E)\simeq\Gamma_{2,\text{ex}}(E)\simeq\frac{\alpha g^4}{\pi t}\frac{\mathbf{K}\left[1-(E/4t)^2\right]}{(E/2-\Delta)^2}\ ,
\end{equation}
with $\mathbf{K}(m)$ the complete elliptic integral of the first kind, and which shows the logarithmic nature of the divergence. Let us note that this singularity has a similar mathematical origin as the one appearing in the single-photon self-energy of two-dimensional lattices~\cite{Gonzalez-Tudela2017a}, whose density of states also appears as the convolution of two one-dimensional ones. However, the corresponding two-photon Lamb shift here does not change sign when crossing the divergence, unlike in the two-dimensional case, because here it is dominated by the second-order contribution energy shift of the upper single-photon transition, $\lambda_2(E)\simeq\alpha\lambda_1(E-\Delta)$, like we show in Fig.~\ref{fig:6}(b).

For completeness, we also show the asymptotic two-excitation amplitude of Eq.~\eqref{eq:psivirtual} in this regime for the different bath statistics in Figs.~\ref{fig:6}(c-e), now plotted as a function of the frequency difference, $\omega-\nu$, and of the total frequency, $\omega+\nu$, around the dressed resonance $\tilde\Omega$. There, we show how, irrespective of the statistics, the excitations are emitted over the whole band, with a larger weight near the band edges, where the spectral density diverges. Their total energy is fixed within the two-photon linewidth, which is twice as large for bosons and suppressed by an order of magnitude for fermions. The statistics also shape the distribution along the frequency difference, which is symmetric (antisymmetric) for bosons (fermions), whereas for independent baths it favors the pairs in which the photon of the upper (lower) transition, $\omega$ ($\nu$), is closer to the edge where $\delta$ ($\Delta$) lies.

\begin{figure}[tb]
    \centering
    \includegraphics[width=\linewidth]{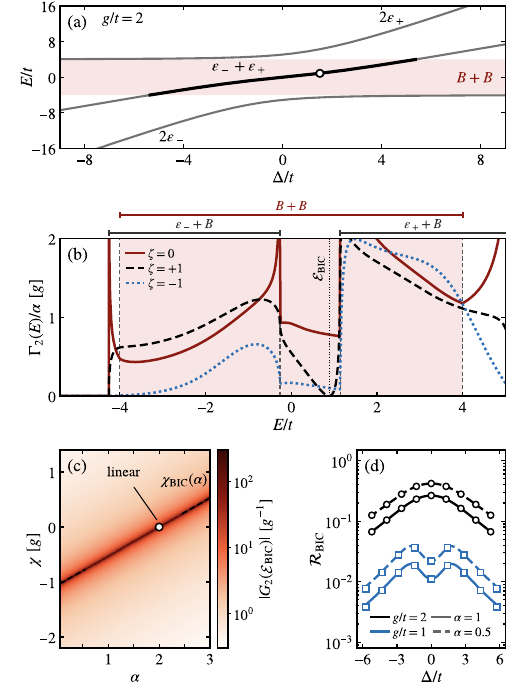}
    \caption{Two-photon bound state in the continuum for identical bosons in the tight-binding band. (a) Energies of the three pair combinations of single-excitation bound states, $2\epsilon_-$, $\epsilon_-+\epsilon_+$ and $2\epsilon_+$, as a function of $\Delta$ for $g/t=2$. Only $\epsilon_-+\epsilon_+$ enters the two-photon band $B+B$ (shaded), in the range of $\Delta$ marked by the thick line; the circle indicates the value $\Delta=1.5t$ used in (b,c). (b) Two-excitation decay rate $\Gamma_2(E)$, divided by $\alpha$, for independent baths (solid red), identical bosons (dashed black) and fermions (dotted blue). The bosonic rate vanishes at $\mathcal{E}_\text{BIC}=\epsilon_-+\epsilon_+$ (dotted line) for any $\alpha$, whereas that of independent baths remains finite. (c) Absolute value of the propagator evaluated at the BIC energy, $|G_2( E)|_{E=\mathcal E_\text{BIC}}$, for $\zeta=+1$ as a function of the two nonlinearities, $\alpha$ and $\chi$. It has a pole for $\chi$ approaching the $\chi_\text{BIC}(\alpha)$ condition (dashed segments) which passes through the linear $\chi=0$ for $\alpha=2$ (circle). (d) Weight of the bound state in the continuum on the doubly-excited state, $\mathcal{R}_\text{BIC}$, as a function of $\Delta$ for $g/t=2$ (black) and $g/t=1$ (blue), and for $\alpha=1$ (solid) and $\alpha=0.5$ (dashed), shown in the range where $\epsilon_-+\epsilon_+$ lies inside $B+B$. Markers are the residues of $G_2(E)$ obtained numerically.}
    \label{fig:7}
\end{figure}

\emph{Two photon BIC.} The second two-excitation finite-band phenomenon is the emergence of two-photon BIC that originates from the two single-excitation bound states $\epsilon_\pm$. To make it observable, one needs both bound states to have a large weight, which can be done by setting $\Delta$ in band or near the edge, $-2t\lesssim\Delta\lesssim2t$, and $g/t\gtrsim1$. The origin of this two-photon BIC can be traced back to the linear bosonic model, where it is clear that two photons can occupy both single-excitation bound states independently. This means that $G_2^\ell(E)$ has poles at energies $2\epsilon_-$, $\epsilon_-+\epsilon_+$ and $2\epsilon_+$. As shown in Fig.~\ref{fig:7}(a), the first and the last pole energies always lie outside the two-excitation band and are ordinary linear twice excited bound states which, when lifting the non-linearity their energies shift resulting in two-body bound states out of the
continuum. However, the mixed pole enters the two-photon band, $|\epsilon_-+\epsilon_+|<4t$, for a wide range of $\Delta$ around the band center, while it remains outside the two half-bound bands, $B+\epsilon_\pm$, by definition. In this regime, the state with one photon in each bound state is degenerate with the two-photon continuum but does not decay into it because it is by a BIC of the linear model. Interestingly, lifting the non-linearity, this mixed pole translates into a zero of the bosonic decay rate for $\forall \alpha,\chi$, since $\Gamma_2^{(+)}(E)\propto\alpha\,\text{Im}[1/G_2^\ell(E)]$ by Eq.~\eqref{eq:Sigma2Kerr}. This is what we show in Fig.~\ref{fig:7}(b), where we plot the exact two-photon decay rate $\Gamma_{2}(E)$ for the different bath statistics, showing how for the identical bosonic bath, it vanishes quadratically at $\epsilon_-+\epsilon_+$, whereas the rate for independent baths or identical fermions remains finite. 

However, besides the zero of the rate, the bound state also requires the emitter's energy to satisfy the pole Eq.~\eqref{eq:Poles}, which is the condition of Eq.~\eqref{eq:BicCondition} with $\mathcal{E}_\text{BIC}=\epsilon_-+\epsilon_+$, i.e., $\chi_\text{BIC}(\alpha)=(1-\alpha/2)(\epsilon_-+\epsilon_+-2\Delta)$. Since the bound states are shifted from the bare linear two excitation energy, $\mathcal{E}_\text{BIC}\neq2\Delta$ (except for $\Delta=0$), the $\chi_\text{BIC}$ that allows for a two-photon bound state in the continuum changes linearly with $\alpha$. This interplay between $\chi$ and $\alpha$ for the BIC condition is explored explicitly in Fig.~\ref{fig:7}(c) by plotting the absolute value of the propagator of $\ket{2}$ at the BIC energy $|G_2(\mathcal E_\text{BIC})|$, as a function of $\chi$ and $\alpha$. There, we see how the pole condition, manifesting as a divergence of $|G_2(\mathcal E_\text{BIC})|$, moves according to the predicted $\chi_\text{BIC}(\alpha)$ dependence. Finally, in Fig.~\ref{fig:7}(d), we plot the residue of this two-photon BIC, which by Eq.~\eqref{eq:TwoBICres} is $\mathcal{R}_\text{BIC}=[1+(\alpha/2)(1/(2R_-R_+)-1)]^{-1}$, giving the population that remains trapped in the BIC at long times. For small $g/t$, the emitter couples poorly to the BIC, being optimal when $\Delta\sim\pm2t$ sits close to the band-edge; while for larger $g/t$, it couples more and is optimal when $\Delta\sim 0$ in the middle of the band, as both single-excitation bound states have large residues there.

\subsection{Giant atom~\label{subsec:giant}}

Finally, we consider the giant atom spectral density of Eq.~\eqref{eq:GA} to address whether the single-photon BICs obtained by self-interference in these setups survive for two excitations in the presence of emitter nonlinearities. Using Eq. \eqref{eq:SingleExcSelf}, the single-excitation self-energy of this bath reads
\begin{equation}\label{eq:Sigma1GA}
    \Sigma_1(E)=-i\frac{\gamma}{2}\left(1+e^{iE\tau}\right)\,,
\end{equation}
so that $\Gamma_1(E)=\gamma[1+\cos(E\tau)]$ and $\lambda_1(E)=(\gamma/2)\sin(E\tau)$. This oscillatory self-energy makes this system feature a single-excitation BIC with energy $\epsilon_B=\Delta$ whenever $\Delta$ satisfies $\Delta\tau=(2j+1)\pi$, with $j\in\mathbb{Z}$. Under this condition, the interference between the two coupling points traps a fraction of the photons between them, and stops the emitter decay. The probability of ending in this BIC is given by the residue, $R_B=(1+\gamma\tau/2)^{-1}$, which approaches one in the Markovian limit, $\gamma\tau\ll1$, where the BIC is mostly $\ket{1}$ emitter-like.

\begin{figure}[tb]
    \centering
    \includegraphics[width=\linewidth]{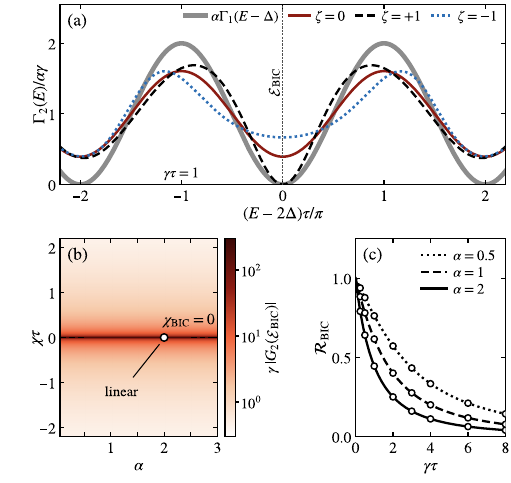}
    \caption{(a) Two-excitation decay rate $\Gamma_2(E)$, divided by $\alpha\gamma$, for $\gamma\tau=1$ and lower transition in the single-photon BIC condition, $\Delta=(2j+1)\pi/\tau$, for $j\in \mathbb Z$. The second-order result $\alpha\Gamma_1(E-\Delta)$ (gray) vanishes periodically due to the self-interference of the photon emitted in the upper transition. The exact rate for independent baths (solid red) and fermions (dotted blue) never vanishes, whereas that of identical bosons (dashed black) vanishes only at $E=\mathcal E_\text{BIC}=2\Delta$, the energy of the two-photon bound state in the continuum. (b) Absolute value of the dimensionless propagator of $\ket{2}$ at the BIC energy, $\gamma |G_2( E)|_{E=\mathcal E_\text{BIC}}$, for bosons and $\gamma\tau=1$, as a function of the two nonlinearities, $\alpha$ and $\chi$, showing the diverging pole only along $\chi_\text{BIC}=0$ (dashed segments) for any $\alpha$, where $\ket 2$ couples to the BIC; the circle marks the linear $\alpha=2,\chi=0$ case. (c) Overlap squared of the BIC with the doubly-excited state, $\mathcal{R}_\text{BIC}$, as a function of $\gamma\tau$ for $\chi=0$ and several values of $\alpha$. Markers are the residues of $G_2(E)$ obtained numerically.}
    \label{fig:8}
\end{figure}

To analyze whether this single-excitation BIC survives for two-excitations, we plot in Fig.~\ref{fig:8}(a) both the second-order decay rate $\alpha\Gamma_1(E-\Delta)=\alpha\gamma\{1+\cos[(E-\Delta)\tau]\}$ in solid gray lines and the exact two-excitation decay rates $\Gamma_{2}^{(\zeta)}$ in different colors for a situation with the lower transition $\Delta$ in the single-excitation BIC condition. From the second order decay rate, it might seem that a two-photon BIC can emerge irrespective of $\Delta$ as long as the upper transition energy satisfies $\delta \tau=(2j+1)\pi$, with $j\in\mathbb{Z}$. However, when calculating the exact two-photon decay rates one can find this is not the case. For example, for independent baths, where we can find a simple analytical expression for the two-photon decay rate [see Appendix~\ref{app:giant}]:
\begin{equation}\label{eq:G2GA}
    \Gamma_2^{(0)}(E)=\alpha\gamma\left\{1+e^{-\gamma\tau/2}\cos[(E-\Delta)\tau]\right\}\ ,
\end{equation}
one can see that it never vanishes exactly for any $E$, as shown in solid red in Fig.~\ref{fig:8}(a). The intuition behind that is that the interference of the photon of the upper transition is damped by the evolution of the lower one during the delay, and the doubly-excited emitter cannot perfectly hold a two-excitation BIC. The dampening of the interference decreases as the Markovian limit is approached, however never being exactly zero for a non-zero delay. A similar cancellation of the self-interference also happens in the fermionic two-excitation decay rate, shown in dotted blue line in Fig.~\ref{fig:8}(a), which features no zeros irrespective of $E$.

On the contrary, the bosonic two-photon decay rate plotted in dashed black line in Fig.~\ref{fig:8}(a) does indeed have a zero at a single $E=2\epsilon_B=2\Delta$ when $\Delta$ satisfies the single-photon BIC conditions, but not at the rest of the zeros of the second-order rate $\alpha\Gamma_1(E-\Delta)$. This is why this zero cannot be attributed solely to the self-interference between the couplings points, but to the pole of $G_2^\ell(E)$, like in the coupled-cavity array bath, that appears here at $\mathcal E_\text{BIC}=2\epsilon_B$, see Eq.~\eqref{eq:BicCondition}. The essential difference with that bath is that here, the BIC energy is not shifted from the bare linear two-excitation energy, $\mathcal E_\text{BIC}=2\Delta$, so that $\chi_\text{BIC}=0$ for any $\alpha$. This difference becomes explicit in Fig.~\ref{fig:8}(b) where we plot $|G_2(\mathcal E_\text{BIC})|$ as a function of $\chi$ and $\alpha$, showing how in this case the BIC survives as the coupling nonlinearity $\alpha$ changes, but not the energy nonlinearity $\chi$, which cannot be compensated, in agreement with the no-go theorem of Ref.~\cite{Chang2026} which considers $\alpha=2$. 

For completeness, we also plot in Fig.~\ref{fig:8}(c) the probability of the doubly-excited emitter ending in the two-excitation BIC, given by the residue of Eq.~\eqref{eq:TwoBICres}, which reads $\mathcal{R}_\text{BIC}=[1+(\alpha/2)(R_B^{-2}-1)]^{-1}$. There, we see how it approaches one in the Markovian limit, $\gamma\tau\ll 1$, where the BIC is purely $\ket 2$ emitter-like; and decreases as the delay $\gamma\tau$ increases, leading to a weaker coupling to the two-excitation BIC, which becomes more photon-like.

\section{Conclusions and outlook}~\label{sec:conclusions}

In summary, we have obtained an exact description of the decay of a doubly-excited nonlinear emitter in structured baths consisting of distinguishable photons, identical bosons and fermions; and used it to characterize how band edges, band gaps and self-interference shape two-photon emission. Close to a band edge, the emitter crosses over between two-body bound states, half-bound states in which only one photon is emitted, and two-photon emission. Two-photon can either be sequential when both transitions lie in the band; or virtual, with broadband and frequency-anticorrelated photons, when the upper one lies in the gap. This virtual regime is the only one whose decay rate depends on the statistics, being enhanced for identical bosons and suppressed for fermions. In a finite band, placing the two transitions in opposite gaps isolates this process from single-photon resonances over the two-photon band. Moreover, identical bosons support two-photon bound states in the continuum without a single-excitation counterpart and no analogue for distinguishable baths. These two-photon BICs can arise from pairs of single-photon bound states out of the continuum, like the ones in coupled-cavity arrays; in which case they survive both the energy and the coupling nonlinearities of the emitter, provided that one compensates the other. When the two-photon BICs arise instead from single-photon BICs, like the ones produced by self-interference in a giant atom; they survive only the coupling nonlinearity.

All these phenomena are within reach for platforms in which bound states and non-Markovian dynamics have been observed, such as superconducting qubits coupled to microwave resonators~\cite{liu17a,Sundaresan2019,Mirhosseini2019,Scigliuzzo2022,Kim2020b,Zhang2022,Owens2022,jouanny_superstrong_2025} and matter-wave emulations~\cite{krinner18a,Kwon2022FormationLattice,Kim2024a}. In other setups, like atoms~\cite{goban13a,thompson13a,goban15a,hood16a,Beguin2020a,Zhou2023,Kim2019a,Samutpraphoot2020,Dordevic2021,Menon2024,Bouscal2024,Margalit2026}, molecules~\cite{Lange2024,fournier2026lattice} or artificial emitters~\cite{Tiranov2023,evans18a,Lukin2022a,Rugar2020,Rugar2021,Hansen2025} coupled to structured waveguides, these phenomena could also be relevant once they reach the necessary level of control and interaction strength. For the fermionic baths, to our knowledge, there is yet no direct implementation of these Hamiltonians, although similar ones have been proposed with quantum dots coupled to electronic leads~\cite{sindel05a}. An alternative could be emulating the fermionic bath using a spin chain with nearest-neighbor interaction or Tonks-Girardeau gas which, after Jordan-Wigner mapping, can emulate a finite-band density of states for fermions~\footnote{To emulate the Van-Hove divergences at the band-edge, the emitter has to couple at the edge of the spin chain, which should also have a $\sqrt{2}$ times larger tunneling than the rest of chain.}.

Beyond the results discussed here, we believe our work opens several directions. The first one is the extension to several emitters, where the exchange of photon pairs through the virtual processes identified here should mediate interactions between doubly-excited emitters, coherent when the two-photon energy lies outside the two-excitation band and dissipative inside it, with a strength and range that depend on the bath statistics and on the number of emitters. The second one is multiphoton scattering: the two-body bound states and half-bound states found here should leave signatures in the transmission and correlations of two photons impinging on the emitter, which would provide a way of probing them without preparing the doubly-excited state. The bound states in the continuum could also be populated from multiphoton scattering \cite{Gu24,Calajo19}. Finally, the exact two-excitation solution is a building block for the regime of many excitations and emitters, where the nonlinear emitters play the role of interacting sites for the bound photons and where the phenomena described here may translate into correlated phases of light.

\section{Acknowledgments}

TLY acknowledges funding from the
Ministry of Science, Innovation and Universities of Spain
FPU22/02005. TR acknowledges funding from the Generación de Conocimientos project PID2023146531NA-I00 and the Ramón y Cajal program RYC2021-032473-I, financed by MCIN/AEI/10.13039/ 501100011033 and the European Union NextGenerationEU/PRTR. AGT acknowledges support from the QuantERA project MOLAR (PCI2024-153449), funded by MICIU/AEI/10.13039/501100011033 and the European Union, and from the CSIC Research Platform on Quantum Technologies PTI-001. AGT also acknowledges support from project PID2024-162384NB-I00, funded by MICIU/AEI/10.13039/501100011033 and FEDER, EU, and from the Programa Fundamentos FBBVA through grant EIC24-1-17304. 
Claude Opus 5.5 has been used to improve the performance of codes, the aesthetics of figures and to obtain some of analytic integral solutions of Appendices~\ref{app:quadratic}-\ref{app:TB}-\ref{app:giant} ``Closed-form expressions", which have been later checked against exact numerical integration. The codes used to produce the figures are openly available \footnote{\url{https://doi.org/10.5281/zenodo.25064667}}.

\bibliographystyle{apsrev4-2}
\bibliography{references}

\appendix

\section{Projection formalism}\label{app:projection}

The evolution operator is the Fourier transform of the retarded propagator, $\hat G(E)=(E-\hat H+i0^+)^{-1}$,
\begin{equation}\label{eq:Fourier}
    \theta(t)\,\hat U(t)=\frac{i}{2\pi}\int dE\ e^{-iEt}\ \hat G(E)\ .
\end{equation}
Within the sector with $n$ excitations, we separate the state without photons, $\hat P=\ket{n}\bra{n}$, from the rest, $\hat Q=\mathbb{I}-\hat P$, which contains at least one photon. Since $\hat H_I$ is the only term connecting both subspaces, and $\hat P\hat H\hat P=E_n\hat P$, inverting $E-\hat H$ by blocks yields Eq.~\eqref{eq:Gn} with
\begin{align}\label{eq:SelfE}
    \nonumber
    \Sigma_n(z)&=\bra{n}\hat H_I\,\hat Q\,\frac{1}{z-\hat Q\hat H\hat Q}\,\hat Q\,\hat H_I\ket{n}\\
    \nonumber
    &=\int d\tilde f\ \frac{|\langle\tilde f|\hat H_I\ket{n}|^2}{z-\tilde E_f}\ ,\\
    \langle\tilde f|\hat G(E)\ket{n}&=\frac{\langle\tilde f|\hat H_I\ket{n}}{E-\tilde E_f+i0^+}\ G_n(E)\ ,
\end{align}
where $|\tilde f\rangle$ are the eigenstates of the projected Hamiltonian, $\hat Q\hat H\hat Q|\tilde f\rangle=\tilde E_f|\tilde f\rangle$, and $\Sigma_n(E)\equiv\Sigma_n(E+i0^+)$ in the main text. Its imaginary part gives the decay rate,
\begin{equation}\label{eq:Decay}
    \Gamma_n(E)=2\pi\int d\tilde f\ \delta(E-\tilde E_f)\,|\langle\tilde f|\hat H_I\ket{n}|^2\ ,
\end{equation}
which has the form of Fermi's golden rule, but with final states that are dressed by the interaction of the remaining excitations with the bath. For $n=1$, $|\tilde f\rangle $ are bare photons $|\omega\rangle\equiv \hat l_\omega^\dagger\ket{\text{vac}}$; whereas for $n=2$ they contain an emitter with one excitation interacting with the photons, and their form depends on the statistics $\zeta$ (see Apps.~\ref{app:independent},~\ref{app:bosons} and~\ref{app:Fermions}).

Introducing Eq.~\eqref{eq:SelfE} into Eq.~\eqref{eq:Fourier}, the long-time evolution is given by the real poles of the integrand: those of $G_n(E)$, at the energies $E=\mathcal E_{n,j}$ of Eq.~\eqref{eq:Poles}, and those at $E=\tilde E_f$,
\begin{align}\label{eq:longtime}
    \nonumber
    \hat U(t)\ket{n}\underset{t\to\infty}{\longrightarrow}&\sum_j\sqrt{\mathcal{ R}_{n,j
    }}\ e^{-i\mathcal E_{n,j}t}\,|\mathcal E_{n,j}\rangle\\
    &+\int d\tilde f\ e^{-i\tilde E_ft}\ G_n(\tilde E_f)\,\langle\tilde f|\hat H_I\ket{n}\,|\tilde f\rangle\ ,
\end{align}
where the first term contains the bound states,
\begin{equation}\label{eq:Boundstate}
    |\mathcal E_{n,j}\rangle=\sqrt{\mathcal R_{n,j}}\left[\ket{n}+\int d\tilde f\ \frac{\langle\tilde f|\hat H_I\ket{n}}{\mathcal E_{n,j}-\tilde E_f}\,|\tilde f\rangle\right]\ ,
\end{equation}
whose normalization fixes $\mathcal R_{n,j}=[1-\partial_E\lambda_n(E)]^{-1}_{E=\mathcal E_{n,j}}$, as in Eq.~\eqref{eq:residues}. The second term describes the emission into the states $|\tilde f\rangle$ with probability density $|G_n(\tilde E_f)\langle\tilde f|\hat H_I\ket{n}|^2$, which, summed over all the final states of energy $E$ with Eq.~\eqref{eq:Decay}, gives the continuum part of the spectral function in Eq.~\eqref{eq:An}.

\section{Distinguishable baths}\label{app:independent}

Here we derive the results of Sec.~\ref{subsec:two} for $\zeta=0$. With two excitations in a distinguishable bath, as the upper and lower bath are independent, i.e. the upper photon cannot be reabsorbed by the lower transition, the projected Hamiltonian with photons, $\hat Q\hat H\hat Q$, is diagonalized by product states of an emitted photon $\ket {\omega}_u$ in the upper bath with bound $\ket{\epsilon_\mu}_l=\sqrt{R_\mu}\left[\ket{1}+\int d\nu\frac{\sqrt{J(\nu)}}{\epsilon_\mu-\nu}\ket{\nu}_l\right]$ and scattering eigenstates $\ket{\nu^+}_l=\ket{\nu}_l+\sqrt{J(\nu)}G_1(\nu)\left[\ket{1}+\int d\nu'\frac{\sqrt{J(\nu')}}{\nu-\nu'+i0^+}\ket{\nu'}_l\right]$ of the lower bath, single-excitation problem~\cite{Fan2007,Shi2015}. This way, the dressed vertex needed for Eq.~\eqref{eq:SelfE} becomes
\begin{align}\label{eq:Gupper}
    \nonumber
    \hat H_I\ket{2}&=\sum_\mu\int d\omega\sqrt{\alpha R_\mu J(\omega)}\ \ket{\omega}_u\otimes\ket{\epsilon_\mu}_l\\
    &+\int d\omega d\nu\sqrt{\alpha J(\omega) J(\nu)}G_1(\nu)\ \ket{\omega}_u\otimes\ket{\nu^+}_l\ .
\end{align}
This leads to the bound-continuum contribution: 
\begin{equation}
    \Sigma^{(0)}_{2\rightarrow\mu}(z)=\alpha R_\mu\int d\omega\frac{J(\omega)}{z-\epsilon_\mu-\omega}\ ,
\end{equation} 
and a continuum-continuum contribution 
\begin{equation}
    \Sigma^{(0)}_{2\rightarrow0}(z)=\alpha \int d\omega d\nu\frac{J(\omega)A_{1\rightarrow0}(\nu)}{z-\omega-\nu}\ ,
\end{equation}
resulting in the decay channels of Eq.~\eqref{eq:decay2}. Both contributions can be unified using $A_{1}(\varepsilon)=\sum_\mu R_\mu\delta(\varepsilon-\epsilon_\mu)+A_{1\rightarrow0}(\varepsilon)$ from Eq.~\eqref{eq:An}, to become
\begin{equation}\label{eq:Sigma2spectral}
    \Sigma_2^{(0)}(z)=\alpha\int d\omega\,d\varepsilon\ \frac{J(\omega)\,A_1(\varepsilon)}{z-\omega-\varepsilon}\ ,
\end{equation}
which, using the spectral relation $G_1(z)=\int d\varepsilon A_1(\varepsilon)/(z-\varepsilon)$ leads to the Eq.~\eqref{eq:selfE2} of the main text.

The asymptotic state of Eq.~\eqref{eq:longtime2} follows from the real poles of Eq.~\eqref{eq:selfE2} other than those of $G_2(E)$. The ones at $E=\omega+\epsilon_\mu$ give the half-bound amplitude $\psi_\mu(\omega)$, with $\ket{\omega;\epsilon_\mu}=\ket{\omega}_u\otimes\ket{\epsilon_\mu}_l$, whereas the pole at $E=\omega+\nu$ gives the two-photon amplitude $\psi(\omega,\nu)$, with $\ket{\omega,\nu}=\hat u_\omega^\dagger\hat l_\nu^\dagger\ket{\text{vac}}$, as given in Eq.~\eqref{eq:amplitudes} of the main text.

Finally, Eq.~\eqref{eq:Sigma2spectral} shows that $\Sigma_2^{(0)}(E)$ has a positive spectral density, which is finite only within $\mathcal B$. Outside it, $\Sigma_2^{(0)}(E)$ is real and decreases monotonically. This means that for distinguishable baths Eq.~\eqref{eq:Poles} has at most one solution in each gap of $\mathcal B$. Moreover, since the spectral density is a convolution with $J(\omega)$, it has no isolated zeros inside $B+B$, and thus no BICs.

\section{Identical bosons}\label{app:bosons}

Here we derive the expressions of Sec.~\ref{subsec:two}  solving first the linear model $\hat H_\ell$ of Eq.~\eqref{eq:Hell}, and then extending it to the nonlinear scenario.

\emph{Linear model.} Since $\hat H_\ell$ is quadratic, the two excitations evolve independently, 
\begin{equation}\label{eq:Linear}
    \hat U_\ell(t)\ket{2}=\frac{1}{\sqrt{2}}[\hat b^\dagger(t)]^2\ket{\text{vac}}\ ,
\end{equation}
where $\hat b^\dagger(t)\ket{\text{vac}}=\hat U(t)\ket{1}$ is the single-excitation evolution of Sec.~\ref{subsec:single}. Thus, projecting over $\ket2$, by the convolution theorem, corresponds to a linear propagator given by $G_2^\ell(E)$ from Eq.~\eqref{eq:G2Lin}. Then, by definition of the propagator, Eq.~\eqref{eq:Gn}, the self energy reads:
\begin{equation}
    \Sigma_2^\ell(E)=E-2\Delta-1/G_2^\ell(E)\ .
\end{equation}
The corresponding linear spectral function is given by the convolution of two single-excitation ones,
\begin{align}\label{eq:A2lin}
    \nonumber
    A_2^\ell(E)=&\sum_{\mu\lambda}R_\mu R_\lambda\,\delta(E-\epsilon_\mu-\epsilon_\lambda)\\
    \nonumber
    &+2\sum_\mu R_\mu\,A_{1\rightarrow0}(E-\epsilon_\mu)\\
    &+\int d\omega\ A_{1\rightarrow0}(\omega)\,A_{1\rightarrow0}(E-\omega)\ .
\end{align}
Its three terms correspond to both excitations bound, with energies $\epsilon_\mu+\epsilon_\lambda$ and weights $(2-\delta_{\mu\lambda})R_\mu R_\lambda$; to one bound and one emitted; and to both emitted. In the same way, the asymptotic state of the linear model follows from the single-excitation one, Eq.~\eqref{eq:longtimesingle}, by squaring
\begin{align}\label{eq:blongtime}
    \nonumber
    \hat b^\dagger(t)\underset{t\to\infty}{\longrightarrow}&\sum_\mu\sqrt{R_\mu}\ e^{-i\epsilon_\mu t}\,\hat\epsilon_\mu^\dagger\\
    &+\int d\omega\ \sqrt{J(\omega)}\ G_1(\omega)\ e^{-i\omega t}\,\hat a_\omega^\dagger\ ,
\end{align}
where $\hat\epsilon_\mu^\dagger$ creates the bound state of Eq.~\eqref{eq:SingleBound}.

A property of the linear model that is central to our results is that $G_2^\ell(E)$ diverges at the sum of any two single-excitation bound-state energies. The reason is that, since the excitations do not interact, the state in which one occupies $\ket{\epsilon_\mu}$ and the other $\ket{\epsilon_\lambda}$ is an exact eigenstate of $\hat H_\ell$, with energy $\epsilon_\mu+\epsilon_\lambda$, and it overlaps with $\ket{2}$. Equivalently, the part of $\bra{1}\hat U(t)\ket{1}$ that does not decay, $\sum_\mu R_\mu e^{-i\epsilon_\mu t}$, yields upon squaring a contribution to the survival amplitude of $\ket{2}$ that oscillates at the frequencies $\epsilon_\mu+\epsilon_\lambda$. Both arguments lead to the first term of Eq.~\eqref{eq:A2lin} and, thus, to a pole of the propagator,
\begin{equation}\label{eq:G2lpole}
    G_2^\ell(E)\simeq\frac{(2-\delta_{\mu\lambda})\,R_\mu R_\lambda}{E-\epsilon_\mu-\epsilon_\lambda}\ ,\quad E\to\epsilon_\mu+\epsilon_\lambda\ .
\end{equation}
Importantly, this holds wherever $\epsilon_\mu+\epsilon_\lambda$ lies. If it falls inside the two-photon continuum $B+B$, the linear model has a BIC there, trivially, since nothing can make two independent bound excitations decay. Whether this state survives the nonlinearity of the emitter is the question addressed below.

\emph{Nonlinear model.} For any $\alpha$ and $\chi$, using the projection formalism of Appendix~\ref{app:projection}, the state $\ket{2}$ couples to the states with photons only through the upper transition, with a vertex $\hat H_I\ket{2}$ proportional to $\sqrt{\alpha}$, while the projected Hamiltonian $\hat Q\hat H\hat Q$ involves only the lower transition and thus depends neither on $\alpha$ nor on $\chi$. From Eq.~\eqref{eq:SelfE}, the self-energy is then $\alpha/2$ times that of the linear model, $\Sigma_2^\ell(E)$, which gives Eq.~\eqref{eq:Sigma2Kerr} for $\forall\alpha,\chi$. Equivalently, as we can obtain the long-time asymptotics of the linear model using Eq. \eqref{eq:Linear} and Eq. \eqref{eq:blongtime}, we can obtain the coupling vertex $\hat H_I\ket{2}$ for the linear model and then generalize it for $\forall\alpha,\chi$ knowing it is proportional to $\sqrt{\alpha}$:
\begin{equation}\label{eq:VertexNonlin}
    e^{-i\tilde E_f t}\langle \tilde f|\hat H_I\ket{2}=\sqrt{\frac{\alpha}{2}}\frac{\langle \tilde f |\hat U_\ell(t\rightarrow \infty)\ket{2}}{G_2^\ell(\tilde E_f)}\ ,
\end{equation}
where $|\tilde f\rangle$ represent possible asymptotic states with photons: a half bound with an outgoing photon $\ket{\omega;\epsilon_\mu}=\hat a_\omega^\dagger\hat\epsilon_\mu^\dagger\ket{\text{vac}}$ or two emitted photons $\ket{\omega,\nu}=\hat a_\omega^\dagger\hat a_\nu^\dagger\ket{\text{vac}}$. With this, using the general long-time formula of Eq.~\eqref{eq:longtime}, we get the results of Eq.~\eqref{eq:amplitudes}, where we define
$\mathcal T(E)=G_2(E)/G_2^\ell(E)$. Introducing Eq.~\eqref{eq:Sigma2Kerr} into Eq.~\eqref{eq:Gn}, the nonlinear propagator can be written as:
\begin{equation}\label{eq:G2nonlin}
    G_2(E)=\frac{G_2^\ell(E)}{\frac{\alpha}{2}-\left[\chi-\left(1-\frac{\alpha}{2}\right)(E-2\Delta)\right]G_2^\ell(E)}\ ,
\end{equation}
which for $\alpha=2$ reduces to the known result for a Kerr resonator, $G_2(E)=G_2^\ell(E)/(1-\chi G_2^\ell(E))$. Using that expression one obtains several formulas on the main text. In particular, using it in $\mathcal T(E)=G_2(E)/G_2^\ell(E)$ leads to Eq.~\eqref{eq:T(E)}. Besides, in combination with the self-energy expression of Eq.~\eqref{eq:Sigma2Kerr}, one can find the decay rate is $\Gamma^{(+)}_2(E)=\pi\alpha A_2^\ell(E)/|G_2^\ell(E)|^2$, which explains the different channels of Eq.~\eqref{eq:decay2} of the main text. While for the linear model, $\chi=0$, $\alpha=2$, the linear poles are given for any combination of single-excitation poles $\epsilon_\mu+\epsilon_\lambda$, lifting the nonlinearity this poles shift in energy and new ones may appear.

\emph{Bound states.} Outside $\mathcal B$, $G_2^\ell(E)$ is real and decreases monotonically between its poles at $\epsilon_\mu+\epsilon_\lambda$. In contrast to independent baths, these poles split each gap into intervals, each of which can host a zero of the denominator of Eq.~\eqref{eq:G2nonlin}, so that several two-body bound states can coexist. If, instead, $\mathcal E_\text{BIC}=\epsilon_\mu+\epsilon_\lambda$ lies inside $B+B$, we can use Eq.~\eqref{eq:G2lpole} around $E\sim\mathcal E_\text{BIC}$ in Eq.~\eqref{eq:G2nonlin}, to obtain
\begin{equation}\label{eq:G2nearBIC}
    G_2(E)\simeq\frac{r}{\frac{\alpha}{2}(E-\mathcal E_\text{BIC})-\left[\chi-\left(1-\frac{\alpha}{2}\right)(E-2\Delta)\right]r}\, ,
\end{equation}
where $r=(2-\delta_{\mu\lambda})R_\mu R_\lambda$.
From, here, we can see the propagator is in general finite at $\mathcal E_\text{BIC}$, which means that the non-linearity dissolved the linear pole condition. The decay rate vanishes there, but there is no bound state because the nonlinearity makes the two bound excitations interact and the BIC of the linear model dissolves into the continuum. Only if the bracket in the denominator vanishes at $\mathcal E_\text{BIC}$, which is the condition of Eq.~\eqref{eq:BicCondition}, $G_2(E)$ keeps the real pole, with the residue $r/[\frac{\alpha}{2}+(1-\frac{\alpha}{2})r]$ of Eq.~\eqref{eq:TwoBICres}.

\section{Identical fermions}\label{app:Fermions}

To solve the fermionic problem, we need to diagonalize the projected Hamiltonian $\hat Q\hat H\hat Q=\Delta\hat \sigma_{11}+\int d\omega\ \omega \ \hat a_\omega^\dagger\hat a_\omega +\int d\omega\ \sqrt{J(\omega)}\left( \hat a^\dagger_\omega \hat \sigma_{01}+\mathrm{h.c.}\right)$, where $\ket{2}$ does not play a role. The key observation to solve is that since the emitter operators has to be fermionic ones to be a physical Hamiltonian, i.e., $\hat \sigma_{11}=\hat f^\dagger\hat f$ and $\hat \sigma_{01(10)}=\hat f^{(\dagger)}$, this projected Hamiltonian is a free fermion one. As such, the diagonal states of $\hat Q\hat H\hat Q$ are now the free fermion two-excitation problem Slater determinants obtained of the single-excitation bound and scattering states:
\begin{align}
    \nonumber
    \ket{\omega^+;\nu^+}&\equiv\frac{1}{\sqrt 2}\left(\ket{\omega^+}\ket{\nu^+}-\ket{\nu^+}\ket{\omega^+}\right) ,\\
    \nonumber \ket{\omega^+;\epsilon_\mu}&\equiv\frac{1}{\sqrt 2}\left(\ket{\omega^+}\ket{\epsilon_\mu}-\ket{\epsilon_\mu}\ket{\omega^+}\right)\ ,\\
    \ket{\epsilon_\mu;\epsilon_\lambda}&\equiv\frac{1}{\sqrt 2}\left(\ket{\epsilon_\mu}\ket{\epsilon_\lambda}-\ket{\epsilon_\lambda}\ket{\epsilon_\mu}\right)\ .
\end{align}

Now the interaction vertex, $\langle\tilde f|\hat H_I\ket{2}=\int d\omega' \sqrt{\alpha J(\omega')}\ \langle\tilde f|\omega';1\rangle$, reads:
\begin{align}
    \nonumber
    &\hat H_I\ket{2}=\sum_{\mu\geq\lambda}\sqrt{\alpha R_\mu R_\lambda}\left(\epsilon_\mu-\epsilon_\lambda\right)\ket{\epsilon_\mu;\epsilon_\lambda}\\
    \nonumber
    &+\sum_\mu\int d\omega\ \sqrt{\alpha R_\mu J(\omega)} G_1(\omega)(\omega-\epsilon_\mu)\ket{\omega^+;\epsilon_\mu}\\
    \nonumber
    &+\int_{\omega>\nu} d\omega d\nu\sqrt{\alpha J(\omega)J(\nu)}G_1(\omega)G_1(\nu)(\omega-\nu)\ket{\omega^+;\nu^+}\ ,
\end{align}
where we use the definition of self energy in Eq.~\eqref{eq:SingleExcSelf}, $G_1(\omega)\Sigma_1(\omega)+1=G_1(\omega)(\omega-\Delta)$, and $\Sigma_1(\epsilon_\mu)=\lambda_1(\epsilon_\mu)=\epsilon_\mu-\Delta$. From these expressions, we can directly see the effect of Pauli exclusion when the resulting states are equivalent due to a zero of the numerator.
With this expression, we can then obtain the identical fermions self energy through Eq.~\eqref{eq:SelfE}, reading:
\begin{align}\label{eq:SelfEFermions}
    \nonumber
    &\Sigma_2^{(-)}(z)=\frac{\alpha}{2} \sum_{\mu,\lambda} R_\mu R_\lambda\frac{(\epsilon_\mu-\epsilon_\lambda)^2}{z-\epsilon_\mu-\epsilon_\lambda}\\
    \nonumber
    &+\alpha \sum_\mu R_\mu\int d\omega\frac{A_{1\rightarrow0}(\omega)(\omega-\epsilon_\mu)^2}{z-\omega-\epsilon_\mu}\\
    &+\frac{\alpha}{2} \int d\omega d\nu\ \frac{A_{1\rightarrow0}(\omega)A_{1\rightarrow0}(\nu)(\omega-\nu)^2}{z-\omega-\nu}\,
\end{align}
and from where we can read the identical decay channels expressed in Eq.~\eqref{eq:decay2}. Moreover, using the single-excitation unified spectral function with poles, $A_1(\varepsilon)=\sum_\mu R_\mu\delta(\varepsilon-\epsilon_\mu)+A_{1\rightarrow0}(\varepsilon)$ from Eq.~\eqref{eq:An}, one can arrive to the final expression of Eq.~\eqref{eq:Sigma2Ferm} used in the main text. Then, using Eq.~\eqref{eq:longtime}, one obtains the long time fermionic amplitudes of Eq.~\eqref{eq:amplitudes}.

Finally, let us note that for this bath, we do not derive closed-form expressions for the self-energy integrals, but just rely on the numerical integration of Eq.~\eqref{eq:Sigma2Ferm} for each particular case. The only simplification we do is to transform the two variable integral into a single one. To do so, we expand $(\omega-\nu)^2=(z-2\omega)\nu+(z-2\nu)\omega-(\omega+\nu)(z-\omega-\nu)$, use $\int d\nu\ \nu A_1(\nu)= \Delta $ (first moment of the spectral function), and $\int d\nu\ \nu A_1(\nu)/(z-\omega-\nu)=[\Delta+\Sigma_1(z-\omega)]G_1(z-\omega)$. Altogether, it results in the single-variable version of the fermionic self-energy that we integrate numerically:
\begin{equation}
    \Sigma_2^{(-)}(z)=\alpha\int d\omega\ (z-2\omega)G_1(z-\omega)\Sigma_1(z-\omega)A_1(\omega)\,.
\end{equation}

\section{Perturbative expansion}\label{app:perturbative}
Here we derive Eqs.~\eqref{eq:Gamma2pert}-\eqref{eq:Gammaog4} of the main text. Using $\hat Q\hat H\hat Q=\hat H_0+\hat Q\hat H_I\hat Q$ in $\hat Q$, the self-energy of Eq.~\eqref{eq:SelfE} for $n=2$ is $\Sigma_2(z)=\bra{2}\hat H_I\hat Q(z-\hat Q\hat H\hat Q)^{-1}\hat Q\hat H_I\ket{2}$, and expanding the resolvent in powers of $\hat H_I$ gives
\begin{equation}\label{eq:Sigma2series}
    \Sigma_2(z)=\sum_{k=0}^{\infty}\bra{2}\hat H_I\,\hat G_0(z)\big[\hat Q\hat H_I\hat Q\,\hat G_0(z)\big]^{k}\hat H_I\ket{2}\ ,
\end{equation}
where only even $k$ contribute, since each $\hat H_I$ changes the photon number by one. We write $\ket{1;\omega}\equiv\hat u_\omega^\dagger\ket{1}$ and $\ket{0;\omega,\nu}\equiv\hat l_\nu^\dagger\hat u_\omega^\dagger\ket{0}$, with bare energies $\Delta+\omega$ and $\omega+\nu$ (for identical particles, $\hat u_\omega=\hat l_\omega\equiv \hat a_\omega$). The interaction acts as $\hat H_I\ket{2}=\sqrt{\alpha}\int d\omega\sqrt{J(\omega)}\ket{1;\omega}$ and $\hat Q\hat H_I\hat Q\ket{1;\omega}=\int d\nu\sqrt{J(\nu)}\ket{0;\omega,\nu}$, where $\hat Q$ removes the return to $\ket{2}$. The $k=0$ term is then $\alpha\int d\omega\,J(\omega)/(z-\Delta-\omega)=\alpha\Sigma_1(z-\Delta)$. For $k=2$ we need the amplitude to reabsorb one photon with the lower transition, which follows from the (anti)commutation relations of Eq.~\eqref{eq:stats}:
\begin{equation}\label{eq:reabsorb}
    \bra{1;\omega'}\hat H_I\ket{0;\omega,\nu}=\sqrt{J(\nu)}\,\delta(\omega'-\omega)+\zeta\sqrt{J(\omega)}\,\delta(\omega'-\nu)\ .
\end{equation}
The first term reabsorbs the photon just emitted and returns to $\ket{1;\omega}$; the second, absent for independent baths ($\zeta=0$), reabsorbs the first photon instead and returns to $\ket{1;\nu}$, with the sign of the exchange. Inserting Eq.~\eqref{eq:reabsorb} in the $k=2$ term of Eq.~\eqref{eq:Sigma2series},
\begin{equation}\label{eq:Sigma2pert}
    \Sigma_2(z)=\alpha\,\Sigma_1(z-\Delta)+\Sigma_{2,\text{dir}}(z)+\zeta\,\Sigma_{2,\text{ex}}(z)+\mathcal{O}(g^6)\ ,
\end{equation}
with
\begin{align}\label{eq:selfog4}
    \nonumber
    &\Sigma_{2,\text{dir}}(z)=\alpha\int d\omega\,d\nu\ \frac{J(\omega)J(\nu)}{(z-\Delta-\omega)^2(z-\omega-\nu)}\ ,\\
    \nonumber
    &\Sigma_{2,\text{ex}}(z)\\
    &\ \ =\alpha\int d\omega\,d\nu\ \frac{J(\omega)J(\nu)}{(z-\Delta-\omega)(z-\omega-\nu)(z-\Delta-\nu)}\,.
\end{align}
The same result follows from the exact self-energies: for $\zeta=0$, $\Sigma_{2,\text{dir}}$ is the first correction when $G_1(z-\omega)=(z-\omega-\Delta)^{-1}+\Sigma_1(z-\omega)(z-\omega-\Delta)^{-2}+\dots$ is inserted in Eq.~\eqref{eq:selfE2}, and for $\zeta=+1$ the expansion of Eq.~\eqref{eq:Sigma2Kerr} gives $\Sigma_{2,\text{dir}}+\Sigma_{2,\text{ex}}$.

Since we are interested in the decay rates in the virtual two-photon regime, let us analyze the imaginary part of these perturbative expansions of the self-energy when the upper transition lies in a gap, $E-\Delta\notin B$. In that case,  the term $\alpha\Sigma_1(E-\Delta)$ is a real Lamb shift, and the denominators $E-\Delta-\omega$ and $E-\Delta-\nu$ do not vanish for $\omega,\nu\in B$. With $z=E+i0^+$, the imaginary part of Eq.~\eqref{eq:selfog4} then comes only from $(E-\omega-\nu+i0^+)^{-1}\to-i\pi\delta(E-\omega-\nu)$, where the two photons are emitted, and $\Gamma_2=-2\,\mathrm{Im}\,\Sigma_2$ gives
the result of Eq.~\eqref{eq:Gammaog4},
where we put $\nu=E-\omega$ on the energy shell. For identical particles, $\zeta=\pm1$, changing variables on $\Gamma_{2,\text{dir}}$ under $\omega\to E-\omega$ combines both into
\begin{align}\label{eq:Gammasym}
    \nonumber
    \Gamma_{2,\text{dir}}(E)+\zeta\Gamma_{2,\text{ex}}(E)=&\pi\alpha\int d\omega\ J(\omega)J(E-\omega)\\
    &\times\left[\frac{1}{E-\omega-\Delta}+\frac{\zeta}{\omega-\Delta}\right]^2\,.
\end{align}

For $\zeta=+1$ and $E\approx\Omega$, it recovers the Markov two-photon emission rate used in the  literature~\cite{GoeppertMayer1931,BreitTeller1940}.

\section{Closed-form expressions for the quadratic dispersion spectral density}\label{app:quadratic}

Here we collect the closed-form expressions for the quadratic dispersion spectral density of Eq.~\eqref{eq:sqrtDOS} that are used in Sec.~\ref{subsec:quadratic}.

\emph{Single excitation.} With the self-energy of Eq.~\eqref{eq:Sigma1quad}, the continuous part of the spectral function reads
\begin{equation}\label{eq:A1quad}
    A_{1\rightarrow0}(E)=\frac{g^2}{2\pi}\frac{\sqrt{2mE}}{(E-\Delta)^2E+g^4m/2}\,\theta(E)\ .
\end{equation}
Since $\Sigma_1(z)$ depends on $z$ only through $s=\sqrt{z}$, with the principal branch of the square root, Eq.~\eqref{eq:Poles} becomes a cubic equation in this variable,
\begin{equation}\label{eq:cubic}
    s_\mu^3-\Delta s_\mu+ig^2\sqrt{\frac{m}{2}}=0\ ,
\end{equation}
and the propagator is a sum over its three roots,
\begin{equation}\label{eq:G1aux}
    G_1(z)=\sum_{\mu}\frac{c_\mu}{\sqrt{z}-s_\mu}\ ,\qquad c_\mu=\frac{s_\mu}{3s_\mu^2-\Delta}\ .
\end{equation}
One root is purely imaginary with positive imaginary part for any $\Delta$, $s_b=i\sqrt{|\epsilon_b|}$, and corresponds to the bound state of Eq.~\eqref{eq:boundquad}, with $R_b=2s_bc_b$. The other two lie in the lower half-plane and do not correspond to poles of $G_1(z)$ in the physical sheet. Inserting Eq.~\eqref{eq:G1aux} in Eq.~\eqref{eq:Fourier}, the excited state amplitude reads
\begin{equation}\label{eq:Utquad}
    \bra{1}\hat U(t)\ket{1}=\sum_\mu b_\mu\,e^{-is_\mu^2t}\,\text{erfc}\left(e^{i3\pi/4}s_\mu\sqrt{t}\right)\ ,
\end{equation}
with $b_\mu=s_\mu c_\mu$, which at long times reduces to the bound-state contribution $R_be^{-i\epsilon_bt}$. For $\Delta=-\frac{3}{2}(g^4m)^{1/3}$ the two roots of the lower half-plane coalesce into a double root, and Eqs.~\eqref{eq:G1aux} and~\eqref{eq:Utquad} have to be replaced by their limit.

\emph{Two excitations: independent baths.} Using Eq.~\eqref{eq:G1aux} in Eq.~\eqref{eq:selfE2}, the decay rates into the half-bound and two-photon channels read $\Gamma_{2\rightarrow b}(E)=\alpha R_b\Gamma_1(E-\epsilon_b)$ and
\begin{align}\label{eq:G20quad}
    \nonumber
    \Gamma_{2\rightarrow0}(E)=&-\alpha g^2\sqrt{2m}\ \theta(E)\\
    &\times\sum_\mu\frac{b_\mu\,\text{sign}(\text{Im}\,s_\mu)}{\sqrt{E-s_\mu^2}}\ ,
\end{align}
and the Lamb shift
\begin{align}\label{eq:lam2quad}
    \nonumber
    \lambda_2(E)=&-\frac{\alpha g^2\sqrt{2m}}{2\pi}\sum_\mu\frac{b_\mu\,\text{sign}(\text{Im}\,s_\mu)}{\sqrt{E-s_\mu^2}}\,L(E,s_\mu^2)\\
    &+\alpha R_b\lambda_1(E-\epsilon_b)\ ,
\end{align}
with
\begin{equation}
    L(E,z)=\ln\left[\text{sign}(E)\,\frac{\sqrt{E-z}-\sqrt{-z}}{\sqrt{E-z}+\sqrt{-z}}\right]\ .
\end{equation}

\emph{Two excitations: identical bosons.} The convolution of Eq.~\eqref{eq:G2Lin} gives
\begin{align}\label{eq:G2lquad}
    \nonumber
    G_2^\ell(E)=&\sum_{\mu,\lambda}\frac{b_\mu b_\lambda}{E-s_\mu^2-s_\lambda^2}\,\big[1+F_{\mu\lambda}(E)+F_{\lambda\mu}(E)\big]\ ,\\
    F_{\mu\lambda}(E)=&\frac{s_\mu}{\sqrt{E-s_\lambda^2}}\left(1+\frac{2}{i\pi}\ln\frac{\sqrt{E-s_\lambda^2}+is_\lambda}{\sqrt{E+i0^+}}\right)\ ,
\end{align}
which determines $\Sigma_2^{(+)}(E)$ through Eq.~\eqref{eq:Sigma2Kerr}, the critical nonlinearity of Eq.~\eqref{eq:chic} through its value at $E=\epsilon_b$, and the decay rate into the half-bound channel, $\Gamma_{2\rightarrow b}^{(+)}(E)=2\pi\alpha R_bA_{1\rightarrow0}(E-\epsilon_b)/|G_2^\ell(E)|^2$.

\emph{Virtual two-photon regime.} For $0<E<\Delta$, the change of variable $\omega=E\sin^2\varphi$ in Eq.~\eqref{eq:Gammaog4} removes the band-edge singularities of the spectral densities, $J(\omega)J(E-\omega)\,d\omega=(g^4m/\pi^2)\,d\varphi$, and the direct and exchange rates reduce to the integrals $\int_0^{\pi/2}d\varphi\,(\Delta-E\cos^2\varphi)^{-m}$, equal to $\pi/[2\sqrt{\Delta(\Delta-E)}]$ for $m=1$ and to $\pi(2\Delta-E)/\{4[\Delta(\Delta-E)]^{3/2}\}$ for $m=2$, which yield Eq.~\eqref{eq:G4quad}. 

\section{Closed-form expressions for the coupled-cavity array spectral density}\label{app:TB}

Here we collect the closed-form expressions for the coupled-cavity array spectral density of Eq.~\eqref{eq:CCA} that are used in Sec.~\ref{subsec:TB}. We denote by $\mathbf{K}(m)$ and $\mathbf{\Pi}(n,m)=\int_0^{\pi/2}d\phi\,(1-n\sin^2\phi)^{-1}(1-m\sin^2\phi)^{-1/2}$ the complete elliptic integrals of the first and third kind.

\emph{Single excitation.} With the self-energy of Eq.~\eqref{eq:Sigma1TB}, the continuous part of the spectral function reads
\begin{equation}\label{eq:A1TB}
    A_{1\rightarrow0}(E)=\frac{g^2}{\pi}\frac{\sqrt{4t^2-E^2}\ \theta(2t-|E|)}{(E-\Delta)^2(4t^2-E^2)+g^4}\ .
\end{equation}
Squaring Eq.~\eqref{eq:Poles} gives a quartic equation, $P(z_\lambda)=(z_\lambda-\Delta)^2(4t^2-z_\lambda^2)+g^4=0$, in terms of whose four roots the propagator reads
\begin{equation}\label{eq:G1TB}
    G_1(z)=\sum_{\lambda=1}^{4}b_\lambda\,\frac{z_\lambda-\Delta+\Sigma_1(z)}{z-z_\lambda}\ ,\qquad b_\lambda=\frac{4t^2-z_\lambda^2}{P'(z_\lambda)}\ .
\end{equation}
Two of the roots are real and satisfy $z_\lambda-\Delta=\Sigma_1(z_\lambda)$. These are the bound states $\epsilon_\pm$ of Eq.~\eqref{eq:boundTB}, with $R_\pm=2b_\pm(\epsilon_\pm-\Delta)$. The other two satisfy $z_\lambda-\Delta=-\Sigma_1(z_\lambda)$ and are not poles of $G_1(z)$ in the physical sheet.

\emph{Two excitations: independent baths.} The two-excitation band is $\mathcal{B}=(B+\epsilon_-)\cup(B+B)\cup(B+\epsilon_+)$, with $B+B=(-4t,4t)$. The decay rates into the half-bound channels are $\Gamma_{2\rightarrow\pm}(E)=\alpha R_\pm\Gamma_1(E-\epsilon_\pm)$, and using Eq.~\eqref{eq:G1TB} in Eq.~\eqref{eq:selfE2}, the one into the two-photon channel reads
\begin{equation}\label{eq:G20TB}
    \Gamma_{2\rightarrow0}(E)=-\frac{4\alpha g^4}{\pi}\,\theta(4t-|E|)\sum_{\lambda}\frac{b_\lambda}{a_+y_\lambda}\,\mathbf{\Pi}\left(\frac{a_-^2}{y_\lambda^2},\frac{a_-^2}{a_+^2}\right)\ ,
\end{equation}
with $y_\lambda=z_\lambda-E/2$ and $a_\pm=2t\pm|E|/2$. The Lamb shift is
\begin{align}\label{eq:lam2TB}
    \nonumber
    \lambda_2(E)=&\ \alpha\sum_{\mu=\pm}R_\mu\lambda_1(E-\epsilon_\mu)\\
    \nonumber
    &+\alpha g^4\,\text{Re}\sum_\lambda b_\lambda\Bigg[\frac{1}{2\sqrt{y_\lambda^2-a_+^2}\sqrt{y_\lambda^2-a_-^2}}\\
    &+\frac{\text{sign}(E)\,y_\lambda}{\pi a_+(a_+^2-y_\lambda^2)}\,\mathbf{\Pi}\left(\frac{4t|E|}{a_+^2-y_\lambda^2},\frac{4t|E|}{a_+^2}\right)\Bigg]\ .
\end{align}

\emph{Two excitations: identical bosons.} The convolution of Eq.~\eqref{eq:G2Lin} gives
\begin{align}\label{eq:G2lTB}
    \nonumber
    G_2^\ell(E)=&\sum_{\mu,\nu=\pm}\frac{R_\mu R_\nu}{E-\epsilon_\mu-\epsilon_\nu}\\
    \nonumber
    &+2\sum_{\mu=\pm}\sum_{\lambda}R_\mu b_\lambda\frac{\Sigma_1(E-\epsilon_\mu)-\Sigma_1(z_\lambda)}{E-\epsilon_\mu-z_\lambda}\\
    &+\sum_{\lambda,\lambda'}b_\lambda b_{\lambda'}\frac{\Sigma_1(z_\lambda)\Sigma_1(z_{\lambda'})-M_\lambda-M_{\lambda'}}{E-z_\lambda-z_{\lambda'}}\ ,
\end{align}
whose first term contains the three poles discussed in the main text, and where $M_\lambda\equiv M(E,z_\lambda)$ is defined as:
\begin{align}\label{eq:MTB}
    \nonumber
    M(E,z)=&\frac{2g^4}{\pi E(z-E-2t)}\Bigg[\mathbf{K}\left(\frac{16t^2}{E^2}\right)\\
    &-\frac{E+4t}{z+2t}\,\mathbf{\Pi}\left(\frac{4t(E+2t-z)}{E(z+2t)},\frac{16t^2}{E^2}\right)\Bigg]\ ,
\end{align}
for $E>0$, and $M(E,z)=[M(-E,-z^*)]^*$ for $E<0$.

\emph{Two-photon window.} For $|E|<4t$ the two spectral densities in Eq.~\eqref{eq:Gammaog4} overlap in an interval of width $4t-|E|$ centered at $\omega=E/2$. When $|\Delta|\gg2t$ the energy denominators of the direct and exchange rates vary little over this interval and can both be replaced by their value at its center, $(\Delta-E/2)^2$, so that $\Gamma_\text{2,dir}(E)\simeq\Gamma_\text{2,ex}(E)\simeq2\pi\alpha(\Delta-E/2)^{-2}\int d\omega\,J(\omega)J(E-\omega)$. Since $\int d\omega\,J(\omega)J(E-\omega)=g^4\,\mathbf{K}[1-(E/4t)^2]/(2\pi^2t)$, this yields Eq.~\eqref{eq:G4TB}.

\section{Closed-form expressions for the giant atom spectral density}\label{app:giant}

Here we collect the closed-form expressions for the giant atom spectral density of Eq.~\eqref{eq:GA} that are used in Sec.~\ref{subsec:giant}.

\emph{Two excitations: independent baths.} The Fourier transform of the spectral density of Eq.~\eqref{eq:GA} only has support at times $0$ and $\pm\tau$, so that the $\Sigma_{2}^{(0)}(E)$ of Eq.~\eqref{eq:selfE2} only involves the single-excitation amplitude at those times, $\Sigma_2^{(0)}(E)=-i(\alpha\gamma/2)[1+e^{iE\tau}\bra{1}\hat U(\tau)\ket{1}]$. To calculate $\bra{1}\hat U(\tau)\ket{1}$, one just has to note that for $t\leq\tau$, the emitter decays as it were locally coupled to a single point, i.e., $\bra{1}\hat U(t)\ket{1}=e^{-i\Delta t-\gamma t/2}$, irrespective of the value of $\Delta\tau$. Summing all up, this gives
\begin{align}\label{eq:S2GA}
    \nonumber
    \Sigma_2^{(0)}(E)&=-i\frac{\alpha\gamma}{2}\left[1+e^{i(E-\Delta)\tau}e^{-\gamma\tau/2}\right]\\
    &=\alpha\,\Sigma_1\!\left(E-\Delta+i\frac{\gamma}{2}\right)\ ,
\end{align}
i.e., $\Gamma_2^{(0)}(E)=\alpha\gamma\{1+e^{-\gamma\tau/2}\cos[(E-\Delta)\tau]\}$ and $\lambda_2^{(0)}(E)=(\alpha\gamma/2)\,e^{-\gamma\tau/2}\sin[(E-\Delta)\tau]$. Beyond this decay rate, we can also use the same expressions to calculate the part of the decay that goes into the single-excitation bound state, that is: $\Gamma_{2\rightarrow B}(E)=\alpha R_B\Gamma_1(E-\epsilon_B)=\alpha\gamma\{1+\cos[(E-\Delta)\tau]\}/(1+\gamma\tau/2)$.

\emph{Two excitations: identical bosons.} The convolution of Eq.~\eqref{eq:G2Lin} gives
\begin{equation}\label{eq:G2lGA}
    G_2^\ell(E)=\frac{1}{S(E)}\,\frac{1+w(E)}{1-w(E)}\ ,
\end{equation}
with
\begin{align}\label{eq:wGA}
    \nonumber w(E)&=\kappa(E)\,e^{-i\Delta\tau}e^{-\gamma\tau[1+\kappa(E)]/2}\ ,\\
    \nonumber\kappa(E)&=\frac{i}{\gamma}\left[E-2\Delta+i\gamma-S(E)\right]\,,\\
    S(E)&=\sqrt{(E-2\Delta+i\gamma)^2+\gamma^2e^{iE\tau}}
\end{align}
which does not depend on the branch chosen for the square root. Under the BIC condition of the main text, the linear propagator has a pole at $E=2\epsilon_B=2\Delta$ with residue $R_B^2$, and Eq.~\eqref{eq:TwoBICres} gives
\begin{equation}\label{eq:RBICGA}
    \mathcal{R}_\text{BIC}=\left\{1+\frac{\alpha}{2}\left[\left(1+\frac{\gamma\tau}{2}\right)^2-1\right]\right\}^{-1}\ .
\end{equation}

\end{document}